\documentclass[%
 reprint,
 superscriptaddress,
 amsmath,amssymb,
 aps,
 prl,
 floatfix,
]{revtex4-2}

\usepackage{graphicx}% Include figure files
\usepackage{dcolumn}% Align table columns on decimal point
\usepackage{bm}% bold math
\usepackage{lineno}
\usepackage{siunitx}
\usepackage[rightcaption]{sidecap}
\usepackage{dutchcal}
\usepackage{verbatim}

\sidecaptionvpos{figure}{c}

\newif\ifincludesupplement
\includesupplementtrue
\begin{document}
\preprint{APS/123-QED}

\title{Measurement of the neutrino-nucleon cross section across four decades in energy with IceCube}

\affiliation{III. Physikalisches Institut, RWTH Aachen University, D-52056 Aachen, Germany}
\affiliation{Department of Physics, University of Adelaide, Adelaide, 5005, Australia}
\affiliation{Dept. of Physics and Astronomy, University of Alaska Anchorage, 3211 Providence Dr., Anchorage, AK 99508, USA}
\affiliation{School of Physics and Center for Relativistic Astrophysics, Georgia Institute of Technology, Atlanta, GA 30332, USA}
\affiliation{Dept. of Physics, Southern University, Baton Rouge, LA 70813, USA}
\affiliation{Dept. of Physics, University of California, Berkeley, CA 94720, USA}
\affiliation{Lawrence Berkeley National Laboratory, Berkeley, CA 94720, USA}
\affiliation{Institut f{\"u}r Physik, Humboldt-Universit{\"a}t zu Berlin, D-12489 Berlin, Germany}
\affiliation{Fakult{\"a}t f{\"u}r Physik {\&} Astronomie, Ruhr-Universit{\"a}t Bochum, D-44780 Bochum, Germany}
\affiliation{Universit{\'e} Libre de Bruxelles, Science Faculty CP230, B-1050 Brussels, Belgium}
\affiliation{Vrije Universiteit Brussel (VUB), Dienst ELEM, B-1050 Brussels, Belgium}
\affiliation{Dept. of Physics, Simon Fraser University, Burnaby, BC V5A 1S6, Canada}
\affiliation{Department of Physics and Laboratory for Particle Physics and Cosmology, Harvard University, Cambridge, MA 02138, USA}
\affiliation{Dept. of Physics, Massachusetts Institute of Technology, Cambridge, MA 02139, USA}
\affiliation{Dept. of Physics and The International Center for Hadron Astrophysics, Chiba University, Chiba 263-8522, Japan}
\affiliation{Department of Physics, Loyola University Chicago, Chicago, IL 60660, USA}
\affiliation{Dept. of Physics and Astronomy, University of Canterbury, Private Bag 4800, Christchurch, New Zealand}
\affiliation{Dept. of Physics, University of Maryland, College Park, MD 20742, USA}
\affiliation{Dept. of Astronomy, Ohio State University, Columbus, OH 43210, USA}
\affiliation{Dept. of Physics and Center for Cosmology and Astro-Particle Physics, Ohio State University, Columbus, OH 43210, USA}
\affiliation{Niels Bohr Institute, University of Copenhagen, DK-2100 Copenhagen, Denmark}
\affiliation{Dept. of Physics, TU Dortmund University, D-44221 Dortmund, Germany}
\affiliation{Dept. of Physics and Astronomy, Michigan State University, East Lansing, MI 48824, USA}
\affiliation{Dept. of Physics, University of Alberta, Edmonton, Alberta, T6G 2E1, Canada}
\affiliation{Erlangen Centre for Astroparticle Physics, Friedrich-Alexander-Universit{\"a}t Erlangen-N{\"u}rnberg, D-91058 Erlangen, Germany}
\affiliation{Physik-department, Technische Universit{\"a}t M{\"u}nchen, D-85748 Garching, Germany}
\affiliation{D{\'e}partement de physique nucl{\'e}aire et corpusculaire, Universit{\'e} de Gen{\`e}ve, CH-1211 Gen{\`e}ve, Switzerland}
\affiliation{Dept. of Physics and Astronomy, University of Gent, B-9000 Gent, Belgium}
\affiliation{Dept. of Physics and Astronomy, University of California, Irvine, CA 92697, USA}
\affiliation{Karlsruhe Institute of Technology, Institute for Astroparticle Physics, D-76021 Karlsruhe, Germany}
\affiliation{Karlsruhe Institute of Technology, Institute of Experimental Particle Physics, D-76021 Karlsruhe, Germany}
\affiliation{Dept. of Physics, Engineering Physics, and Astronomy, Queen's University, Kingston, ON K7L 3N6, Canada}
\affiliation{Department of Physics {\&} Astronomy, University of Nevada, Las Vegas, NV 89154, USA}
\affiliation{Nevada Center for Astrophysics, University of Nevada, Las Vegas, NV 89154, USA}
\affiliation{Dept. of Physics and Astronomy, University of Kansas, Lawrence, KS 66045, USA}
\affiliation{UCLouvain, Centre for Cosmology, Particle Physics and Phenomenology, CP3, Chemin du Cyclotron 2, 1348 Louvain-la-Neuve, Belgium}
\affiliation{Department of Physics, Mercer University, Macon, GA 31207-0001, USA}
\affiliation{Dept. of Astronomy, University of Wisconsin{\textemdash}Madison, Madison, WI 53706, USA}
\affiliation{Dept. of Physics and Wisconsin IceCube Particle Astrophysics Center, University of Wisconsin{\textemdash}Madison, Madison, WI 53706, USA}
\affiliation{Institute of Physics, University of Mainz, Staudinger Weg 7, D-55099 Mainz, Germany}
\affiliation{Department of Physics, Marquette University, Milwaukee, WI 53201, USA}
\affiliation{Institut f{\"u}r Kernphysik, Universit{\"a}t M{\"u}nster, D-48149 M{\"u}nster, Germany}
\affiliation{Bartol Research Institute and Dept. of Physics and Astronomy, University of Delaware, Newark, DE 19716, USA}
\affiliation{Dept. of Physics, Yale University, New Haven, CT 06520, USA}
\affiliation{Columbia Astrophysics and Nevis Laboratories, Columbia University, New York, NY 10027, USA}
\affiliation{Dept. of Physics, University of Oxford, Parks Road, Oxford OX1 3PU, United Kingdom}
\affiliation{Dipartimento di Fisica e Astronomia Galileo Galilei, Universit{\`a} Degli Studi di Padova, I-35122 Padova PD, Italy}
\affiliation{Dept. of Physics, Drexel University, 3141 Chestnut Street, Philadelphia, PA 19104, USA}
\affiliation{Physics Department, South Dakota School of Mines and Technology, Rapid City, SD 57701, USA}
\affiliation{Dept. of Physics, University of Wisconsin, River Falls, WI 54022, USA}
\affiliation{Dept. of Physics and Astronomy, University of Rochester, Rochester, NY 14627, USA}
\affiliation{Department of Physics and Astronomy, University of Utah, Salt Lake City, UT 84112, USA}
\affiliation{Dept. of Physics, Chung-Ang University, Seoul 06974, Republic of Korea}
\affiliation{Oskar Klein Centre and Dept. of Physics, Stockholm University, SE-10691 Stockholm, Sweden}
\affiliation{Dept. of Physics and Astronomy, Stony Brook University, Stony Brook, NY 11794-3800, USA}
\affiliation{Dept. of Physics, Sungkyunkwan University, Suwon 16419, Republic of Korea}
\affiliation{Institute of Physics, Academia Sinica, Taipei, 11529, Taiwan}
\affiliation{Dept. of Physics and Astronomy, University of Alabama, Tuscaloosa, AL 35487, USA}
\affiliation{Dept. of Astronomy and Astrophysics, Pennsylvania State University, University Park, PA 16802, USA}
\affiliation{Dept. of Physics, Pennsylvania State University, University Park, PA 16802, USA}
\affiliation{Dept. of Physics and Astronomy, Uppsala University, Box 516, SE-75120 Uppsala, Sweden}
\affiliation{Dept. of Physics, University of Wuppertal, D-42119 Wuppertal, Germany}
\affiliation{Deutsches Elektronen-Synchrotron DESY, Platanenallee 6, D-15738 Zeuthen, Germany}

\author{R. Abbasi}
\affiliation{Department of Physics, Loyola University Chicago, Chicago, IL 60660, USA}
\author{M. Ackermann}
\affiliation{Deutsches Elektronen-Synchrotron DESY, Platanenallee 6, D-15738 Zeuthen, Germany}
\author{J. Adams}
\affiliation{Dept. of Physics and Astronomy, University of Canterbury, Private Bag 4800, Christchurch, New Zealand}
\author{J. A. Aguilar}
\affiliation{Universit{\'e} Libre de Bruxelles, Science Faculty CP230, B-1050 Brussels, Belgium}
\author{M. Ahlers}
\affiliation{Niels Bohr Institute, University of Copenhagen, DK-2100 Copenhagen, Denmark}
\author{J.M. Alameddine}
\affiliation{Dept. of Physics, TU Dortmund University, D-44221 Dortmund, Germany}
\author{S. Ali}
\affiliation{Dept. of Physics and Astronomy, University of Kansas, Lawrence, KS 66045, USA}
\author{N. M. Amin}
\affiliation{Bartol Research Institute and Dept. of Physics and Astronomy, University of Delaware, Newark, DE 19716, USA}
\author{K. Andeen}
\affiliation{Department of Physics, Marquette University, Milwaukee, WI 53201, USA}
\author{C. Arg{\"u}elles}
\affiliation{Department of Physics and Laboratory for Particle Physics and Cosmology, Harvard University, Cambridge, MA 02138, USA}
% ...

\collaboration{IceCube Collaboration}
\email{analysis@icecube.wisc.edu}

\date{\today}

\begin{abstract}
High-energy neutrinos are attenuated by the Earth in proportion to their interaction cross section, making our planet a natural laboratory for probing neutrino–nucleon scattering. We present a measurement of the averaged neutrino/antineutrino--nucleon deep-inelastic scattering cross section from \SI{750}{\giga\electronvolt} to \SI{10}{\peta\electronvolt} using 10 years of IceCube data. Our result connects measurements at accelerators and high-energy neutrino observatories using a sample of both atmospheric and astrophysical neutrinos. By combining (statistically independent) track-like and shower-like event selections, we achieve sub-10\% precision up to \SI{200}{\tera\electronvolt} and leading constraints up to \SI{10}{\peta\electronvolt}. 
\end{abstract}

\maketitle

\textit{Introduction}--- Attenuation of high-energy neutrinos in the Earth is a function of the neutrino–nucleon deep-inelastic scattering (DIS) cross section, such that the directional attenuation of Earth-crossing neutrino fluxes is a direct observable of this fundamental Standard Model (SM) process for optical neutrino telescopes~\cite{i3_detector, km3net, baikal, pone, trident} at TeV--PeV energies. Mediated by exchange of the $W^\pm$ and $Z^0$ gauge bosons, DIS produces either a charged lepton (charged-current, CC) or a final-state neutrino (neutral-current, NC) along with a hadronic cascade. This SM interaction has been measured by many accelerator and underground~\cite{pdg2026} neutrino experiments at GeV--TeV energies, but IceCube can do so in a kinematic regime inaccessible to laboratory-based detectors. 

In the perturbative QCD formalism, the cross section is characterized by $Q^2$ (the transferred negative 4-momentum squared) and Bjorken $x$ (the longitudinal momentum fraction carried by the struck parton in the nucleon); the inelasticity $y$, the fraction of neutrino energy deposited into the hadronic system, follows from relativistic kinematics. The interaction probability is determined by parton distribution functions (PDFs)~\cite{pdf4lhc, klasen_paukkunen}, which encode the nucleon's partonic structure, and are constrained by scattering data (public repository \texttt{LHAPDF}~\cite{lhapdf}). At extreme energies of $\mathcal{O}$(PeV), interactions kinematically extend $x \leq 10^{-7}$, where PDFs carry substantial modeling uncertainty. Moreover, for target nucleons bound in nuclei (predominantly O, Si, Mg, and Fe in the Earth), PDFs are suppressed at small $x$ by nuclear shadowing~\cite{shadowing}.

Standard Model calculations, including CSMS~\cite{csms} and WCG~\cite{weigel}, differ at the 5--10\% level across the TeV--PeV energy range, reflecting sensitivity to perturbative QCD treatments (especially DGLAP evolution~\cite{dis_book} from the low-$Q^2$ data that constrain small-$x$ PDFs up to the typical $Q^2 \sim \mathcal{O}(M_{W,Z}^2)$ of these interactions) and choice of input PDF measurements.
Measurement of the cross section here tests quantum chromodynamics at very high gluon density, probing gluon saturation and nuclear shadowing~\cite{paakkinen2026, coopersarkar2026heralowx}, and constrains new physics scenarios such as leptoquarks~\cite{leptoquark, leptoquark_wp} or new spatial dimensions~\cite{Connolly_2011, extra_dim}. When discussing electron antineutrinos at super-PeV energies, the Glashow Resonance~\cite{glashow_theory} also introduces an independent interaction channel to DIS, which is treated as background for the purposes of this analysis. 

\begin{figure*}[ht!]
    \centering
    \includegraphics[width=\textwidth]{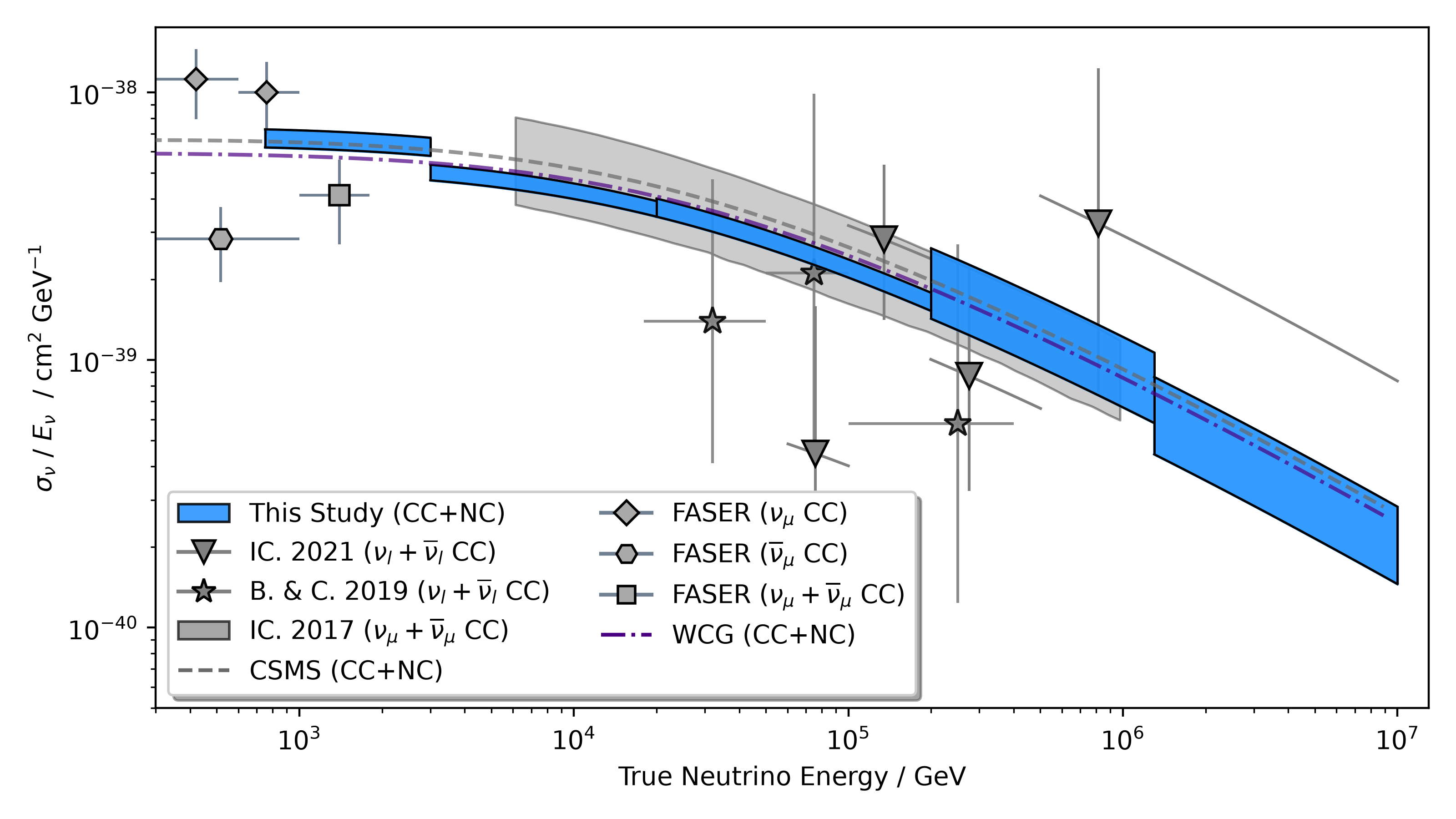}
    \caption{Overview of neutrino cross section measurements reported in the last decade. This result closes the gap between measurements performed by accelerator experiments (FASER~\cite{faser_new}) and naturally occurring sources (IceCube, abbr. IC.~\cite{i3_xsec, hese_xsec}, also public data analysis {B.~\&~C.}~\cite{hese_pub}). Five blue bands indicate the full 68\% confidence interval (CI) derived from 1D profile likelihood scans. Each band is defined by an independent scaling factor fitted simultaneously, with each shape constructed relative to the baseline CSMS~\cite{csms} model. Central values and the two-sided 68\% CI are shown in table~\ref{tab:results}. Parameter correlations are discussed in the End Matter. The dashed lines for the CSMS (gray)~\cite{csms} and isoscalar WCG (indigo)~\cite{weigel} calculations are included for comparison, summed over CC+NC, averaged over {$\nu$~\&~$\overline{\nu}$}.}
    \label{fig:results}
\end{figure*}

Neutrino telescopes, operating at energies largely inaccessible to accelerator experiments, gain sensitivity to the cross section through the directional dependence of neutrino absorption in the Earth. The degree to which the neutrino flux is attenuated \textit{en-route} to the detector is determined jointly by the cross section and the density column traversed. This attenuation enables measurement of the interaction cross section, knowing the amount of matter traversed. This method~\cite{Gonzalez_Garcia_2008, Klein:2020chapter} was demonstrated previously by IceCube~\cite{i3_xsec, IceCube:2021ICRC1158, hese_pub, hese_xsec}; the present analysis substantially expands the energy range and employs a significantly larger dataset.

\textit{Measurement landscape}--- In this Letter, we report the measurement of the neutrino-nucleon DIS cross section spanning four decades in neutrino energy, including the transition region from accelerator experiments to neutrino-telescope regimes (Fig.~\ref{fig:results}). This measurement connects in neutrino energy accelerator-based results~\cite{nutev, faser_new} to previous IceCube measurements~\cite{i3_xsec, hese_pub, hese_xsec}. We find no significant deviations from the theoretical framework of the Standard Model, despite relying on fundamentally different neutrino sources, detector technologies, and target materials. Relative to previous measurements, this analysis results in overall smaller uncertainties across the probed energy range, with the largest decrease occurring below \SI{200}{\tera\electronvolt}.

\textit{Neutrino Fluxes}--- This study considers neutrino fluxes in the energy range \SI{100}{\giga\electronvolt} to \SI{10}{\peta\electronvolt}, including contributions from atmospheric and astrophysical neutrinos. Atmospheric neutrinos are created when cosmic rays~\cite{h3a} interact with Earth's atmosphere~\cite{mceq}. So-called ``conventional'' neutrinos are produced through the decay chains of $\pi$ and $K$ mesons, while ``prompt'' neutrinos are produced with higher energies mainly through the decay of charmed mesons~\cite{icecube_prompt}. Astrophysical neutrinos are instead produced throughout the Universe, with some linked to astrophysical sources~\cite{ngc,txs,galactic_plane}. The all-sky ``diffuse'' flux is described here by an isotropic broken power law (BPL) with a free normalization and independent spectral indices above and below a specified break energy~\cite{combined_fit_prl}, assuming an equal flavor ratio of $\nu_e:\nu_\mu:\nu_\tau = 1:1:1$ and an equal number of neutrinos to antineutrinos at Earth due to neutrino oscillations~\cite{osc_at_earth}. Above \SI{1}{\peta\electronvolt}, the {broken power law} is replaced by a new component, described by a power-law with an independent normalization and fixed index of $2$~\cite{ehe}. This decouples the PeV flux prediction from the BPL, whose behavior is driven primarily by TeV-energy neutrinos.

\textit{Neutrino propagation}--- The cross section per nucleon ($\mathrm{\sigma}$) is related to the number of %detected events (${N}$) by:
expected interactions (${\mu}$) by:
\begin{equation}
\mu(\Phi_D, \sigma) \propto \Phi_D(E_\nu, \theta_\nu;\mathrm{\sigma}) \times \mathrm{\sigma}(E_\nu),
\label{rate_eq}
\end{equation}
where $E_\nu$ is the neutrino energy, $\theta_\nu$ the incoming neutrino angle, and $\Phi_D$ the flux at the detector. Unlike accelerator-based experiments, which measure the interaction probability directly, neutrino telescopes additionally gain \textit{indirect} sensitivity to the cross section through attenuation of the Earth-crossing neutrino flux. 

Interactions during propagation modify both the normalization and energy spectrum of $\Phi_{D}$ such that: 
\begin{equation}
\Phi_{D}(E_{\nu},\theta_{\nu},\mathrm{\sigma}) = \mathcal{P}[\Phi_{0}(E_\nu,\theta_{\nu}), \mathrm{\sigma}(E_\nu),\rho(\theta_\nu)],
\label{eq_prop}
\end{equation}
where $\mathcal{P}$ is the propagation operator~\cite{nusquids}, and $\rho$ the column density. The propagation operator incorporates CC and NC interactions, $\nu_\tau$ regeneration~\cite{tau_regen}, and interactions via the Glashow resonance~\cite{glashow_theory}. The Earth's density profile and composition are described using the Preliminary Reference Earth Model (PREM)~\cite{prem}.

\begin{figure}[ht]
    \centering
    \includegraphics[width=\linewidth]{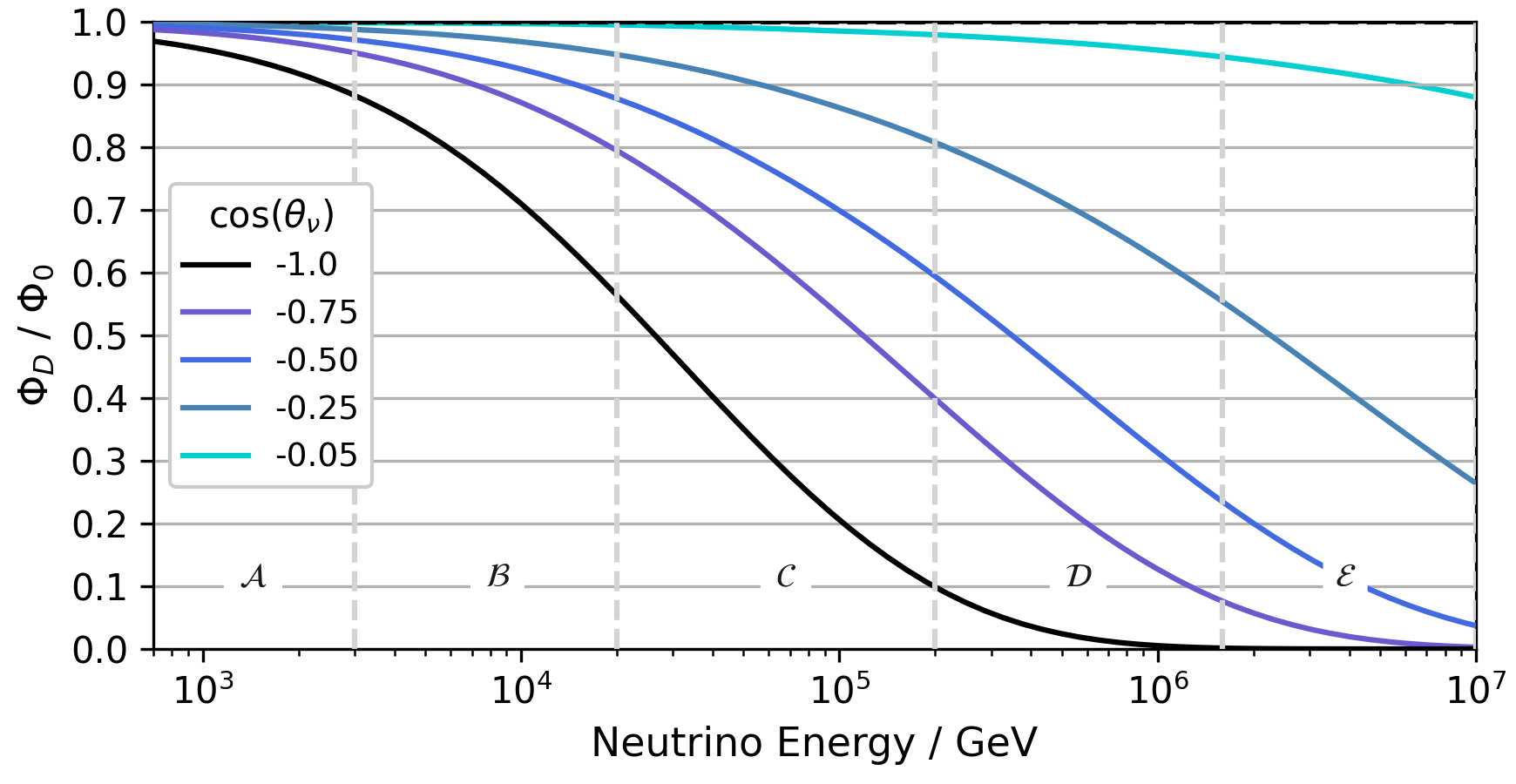}
    \caption{Attenuation of the neutrino flux as a function of neutrino energy for several representative trajectories~\cite{nusquids}. An angle of $\mathrm{cos}(\theta_\nu)=-1.0$ is core-crossing, traveling the full Earth diameter, passing through the iron-rich Earth core~\cite{prem}. Near horizontal neutrinos of $\mathrm{cos}(\theta_z) \approx -0.1$ travel shorter paths through less dense material. For a given trajectory, the attenuation increases with energy due to increasing $\mathrm{\sigma}$. Letters $\mathcal{A-E}$ denote the five regions in $E_{\nu}$ over which the cross section is measured. Attenuation is weakest within $\mathcal{A}$, where $\mathrm{\sigma}$ is smallest, but still results in a $\sim\!5\%$ decrease in the core-crossing flux.}
    \label{fig_prop}
\end{figure}

Figure~\ref{fig_prop} shows attenuation of the neutrino flux for representative values of $\mathrm{cos}$($\theta_{\nu}$) in the regions of neutrino energy considered in this Letter. The attenuation of $\Phi_{0}$ is continuous --- for a given neutrino energy, $\Phi_D / \Phi_0$ varies as a function of $\theta_{\nu}$ ($\rho$).

Existing literature~\cite{Gonzalez_Garcia_2008, i3_xsec} frequently describes the relevance of Earth attenuation starting from around {$E_{\nu}$\,$\approx$\,\SI{30}{\tera\electronvolt}} (core-crossing $\Phi_D\approx 0.5\times\Phi_0$). However, even at $E_\nu \simeq$\,\SI{1}{\tera\electronvolt}, this effect is still $\sim\!5\%$ for core-crossing events (Fig.~\ref{fig_prop}). This distinction is important for separating the cross section from the flux normalization: through Eq.~\ref{rate_eq} alone the two are degenerate, whereas the angular dependence of $\Phi_D$ is unique to $\mathrm{\sigma}$. As the flux spans all energies, this signature, strongest at high energies, also constrains the flux where attenuation is weak. We exploit this in our analysis.

\begin{figure}
    \centering
    \includegraphics[width=\linewidth]{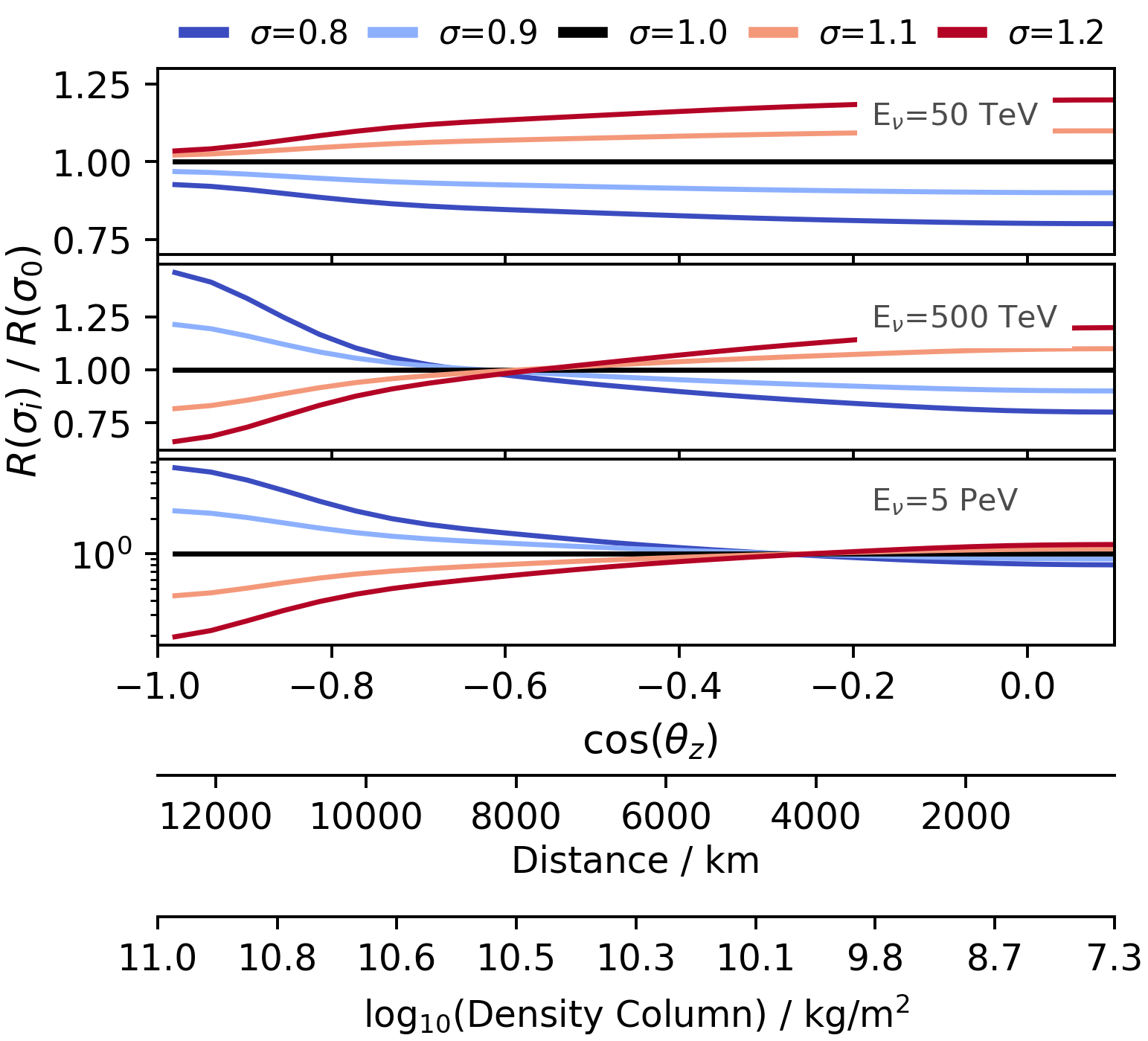}
    \caption{Change in expectation relative to $\mathrm{\sigma}_0=1.0$ (CSMS~\cite{csms}) for three representative neutrino energies ($E_{\mathrm{\nu}}$) relative to the neutrino angle ($\mathrm{cos}(\theta_\nu)$) and cross section hypothesis ${\mathrm{\sigma}_i}$. Down-going and horizontal regions scale directly with ${\mathrm{\sigma}_i}$ independent of energy, though the amount of matter required to invert the relationship decreases with energy. At PeV energies, small changes in the cross section can dramatically shift the expectation, even for events which only probe the Earth's mantle or crust. 
    }
    \label{fig:method}
\end{figure}

\textit{Cross section scaling}--- From Eq.~\ref{rate_eq}, the expectation ($\mu$) depends on the degree of flux attenuation and the interaction probability with the detector, both of which are dependent on the cross section. To investigate this dependence, alternative cross section hypotheses ($\mathrm{\sigma}_i$) are introduced:
\[
    \mathrm{\sigma}_i = \mathrm{{N}}_{i} \times (\mathrm{\sigma_{CC}}+\mathrm{\sigma_{NC}})\, ,
\]
\noindent where $\mathrm{{N}}_{i}$ is a scaling factor, keeping the ratio of $\mathrm{\sigma_{CC}}/\mathrm{\sigma_{NC}}$ fixed. This Letter uses CSMS~\cite{csms} as the baseline calculation. Fig.~\ref{fig:method} illustrates how various choices of $\mathrm{\sigma}_i$ modify $\mu$.

The direct scaling is clearest for down-going events ($\Phi_D=\Phi_0$) across all energies. At \SI{50}{\tera\electronvolt} the competing direct and indirect effects are roughly equal for core-crossing neutrinos, establishing a pivot point. For higher energies (\SI{500}{\tera\electronvolt}, \SI{5}{\peta\electronvolt} shown in the middle and bottom panels of Fig.~\ref{fig:method}), increasing $\mathrm{\sigma}_i$ decreases $\mu$ for most $\theta_{\nu}$. Conversely, core-crossing events with \SI{5}{\peta\electronvolt} of energy are enhanced by a factor of five for $\mathrm{\sigma}_i=0.8\times\mathrm{\sigma}_{\mathrm{CSMS}}$. This rapid scaling for PeV-scale up-going events underscores how moderate cross section calculation uncertainties, including those inherited from extrapolation of PDFs to small $x$, are especially relevant for studies using samples of extremely-high energy neutrinos.

\textit{Data sample}--- The IceCube Neutrino Observatory is a cubic-kilometer neutrino detector located at the geographic South Pole. This analysis uses data collected between May 2010 to May 2021 with the completed IceCube-Gen1 detector configuration~\cite{i3_detector}. 
IceCube detects Cherenkov light emitted by charged particles produced in neutrino interactions with the Antarctic glacial ice~\cite{i3_pmt,i3_dom}, where the observed patterns are used to infer the neutrino energy, incoming direction, and interaction morphology. 

\begin{figure}
    \centering
    \includegraphics[width=\linewidth]{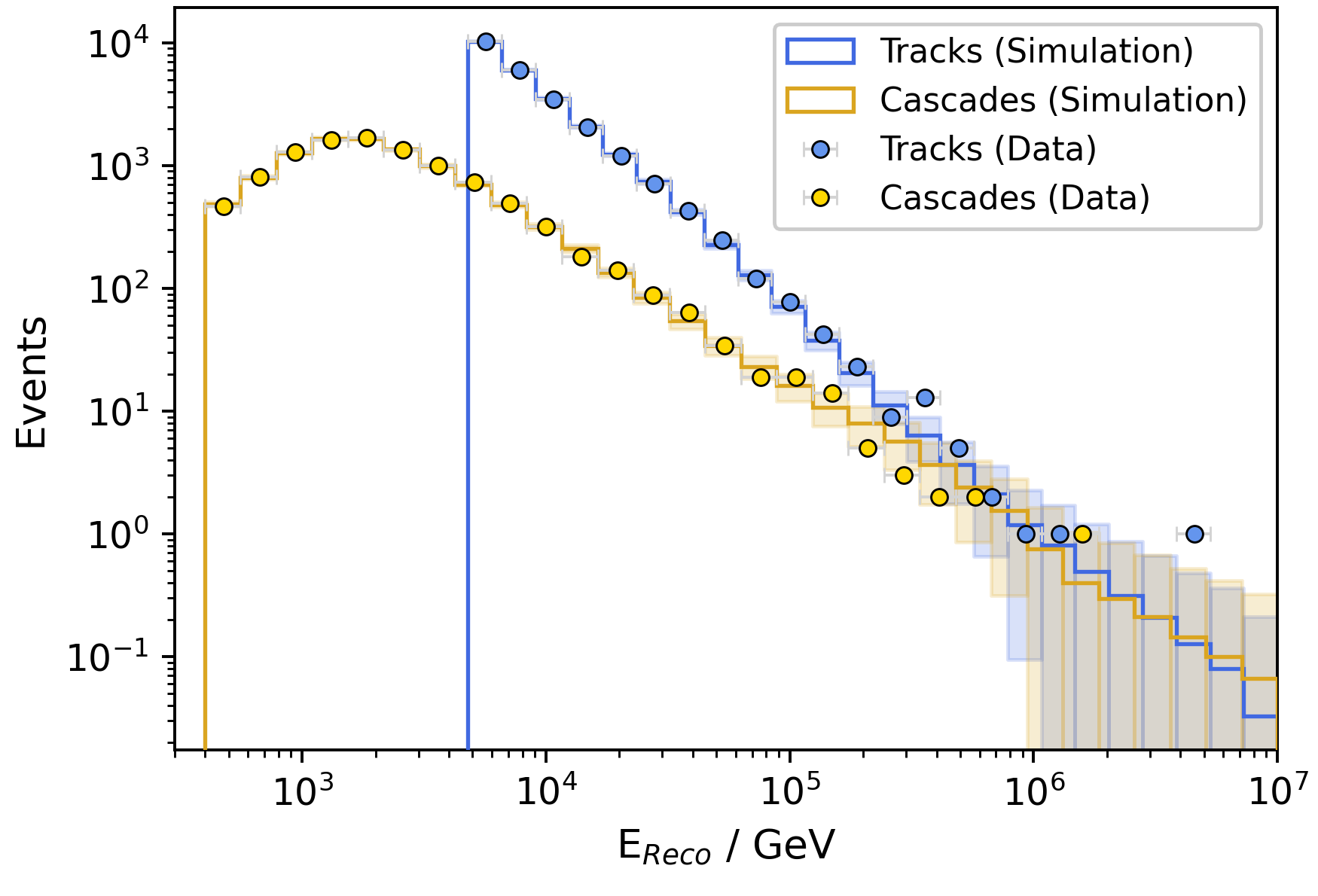}
    \caption{Data histograms in reconstructed energy for both Tracks (blue) and Cascades (gold), as well as each sample's Monte Carlo expectation post-fit. The shaded regions reflect the variance on the expectation combined with the uncertainty due to the finite Monte Carlo statistics. Reconstruction techniques for Tracks and Cascades vary -- the energies shown here are proxies so not directly comparable across samples.}
    \label{fig:data}
\end{figure}

Two statistically independent event selections are combined~\cite{combined_fit_prl, combined_fit_prd}: the larger Northern-Sky Tracks sample ($N_\mathrm{Events}=24{,}780$, $E_\mathrm{Reco} \gtrsim 4.8$\,TeV), dominated by $\nu_\mu$ CC interactions~\cite{i3_tracks}, and the all-sky contained Cascades sample ($N_\mathrm{Events}=10{,}311$), dominated by $\nu_e$ CC, $\nu_\tau$ CC, and NC interactions~\cite{i3_cascades}. Complete simulations of all flavors and interaction modes (CC, NC, Glashow) are performed~\cite{leptoninjector}. The reconstructed energy distribution is shown in Fig.~\ref{fig:data} for both Tracks and Cascades, as well as the Monte Carlo expectations. For Tracks, the reconstructed energy is an estimate of the muon energy as it passes through the detector~\cite{i3_muon_reco}, and for Cascades the reconstructed energy is the total energy deposited in the detector~\cite{i3_energy_reco}.

In total, the sample is composed of over over 90\% CC interactions, owing to the CC-dominated Track sample and the smaller NC cross section. The selected $\nu:\overline{\nu}$ ratio is $\sim\!1.5:1$ where the atmospheric flux dominates and valence-quark scattering gives $\sigma_{\nu}>\sigma_{\overline{\nu}}$. Above \SI{100}{\tera\electronvolt}, the astrophysical flux becomes dominant and $\sigma_{\overline\nu}$ approaches $\sigma_{\nu}$, these two features result in the ratio of selected $\nu: \overline{\nu}$ to approach unity~\cite{quigg}.

The complementary strengths of the two samples provide sensitivity to zenith- and energy-dependent signatures. Pointing resolution for muons above \SI{100}{\tera\electronvolt} is $0.3^{\circ}$, where the reconstructed muon direction is used as a proxy for the neutrino direction. For muons crossing the detector, an energy resolution of only 65\% is achieved~\cite{i3_muon_reco}, while for so-called ``starting events,'' comprising less than 40\% of selected Track events, energy resolution improves to around 26\%~\cite{i3_starting}. For Cascades this improves significantly to 8\% for a \SI{100}{\tera\electronvolt} neutrino~\cite{i3_energy_reco}.

Compared to previous studies with these samples~\cite{combined_fit_prl, combined_fit_prd, i3_tracks, i3_cascades, i3_starting}, modest improvements in event reconstruction and data-Monte Carlo agreement are achieved through implementation of the latest detector ice model~\cite{ice_tilt,ftp_ice}. The largest impact is seen in the Cascade direction resolution, improving by over 30\% at \SI{10}{\tera\electronvolt}, converging to a modest improvement (between 3--5\%) above \SI{100}{\tera\electronvolt}~\cite{Abbasi_2024}.

\textit{Analysis implementation}--
The neutrino cross section is inferred by comparing the predicted signatures of alternative cross section hypotheses ($\mathrm{\sigma}_i$) with the observed event distributions through a forward-folding Poisson-based binned likelihood fit: 
\begin{equation}
    \mathcal{L}(\boldsymbol{\theta},\boldsymbol{\eta})=
    \prod_{i=1}^{N_x}
    \prod_{j=1}^{N_y}
    \frac{
        \mu_{ij}(\boldsymbol{\theta},\boldsymbol{\eta})^{n_{ij}}
        e^{-\mu_{ij}(\boldsymbol{\theta},\boldsymbol{\eta})}
        }{
    n_{ij}!
}\,,
\end{equation}

\noindent where $\boldsymbol{\theta}$ are the signal parameters, $\boldsymbol{\eta}$ nuisance parameters, and the indices $(i,j)$ extend over reconstructed energy and cosine zenith.
The weight of each Monte Carlo neutrino is parameterized as a function of $\mathrm{\sigma}_i$, such that the per-event expectation can be evaluated for arbitrary values of $\mathrm{\sigma}_i$ during fitting without re-simulation.
The statistically independent Tracks and Cascades samples are fitted simultaneously. 

To investigate both the scale and energy dependence of the cross section, $E_{\nu}$ is first separated into five discrete energy regions. The regions $\mathcal{A-E}$ are: [\SI{750}{\giga\electronvolt}, \SI{3}{\tera\electronvolt}, \SI{20}{\tera\electronvolt}, \SI{200}{\tera\electronvolt}, \SI{1.3}{\peta\electronvolt}, \SI{10}{\peta\electronvolt}], where the widths are chosen to approximately balance event statistics and signal parameter sensitivity. Scale factors ({N}$^{\mathcal{A-E}}$) describing alternative normalizations to the baseline model are introduced to the fit, creating a piecewise-style construction where $\boldsymbol{\theta} = (\theta_1, ... ~\theta_5) = (\mathrm{{N}}^{\mathcal{A}},... ~\mathrm{{N}}^{\mathcal{E}})$.
\noindent The measured per-region cross section $\mathrm{\hat{\sigma}}^{\mathcal{A-E}}$ is then extracted by re-applying the baseline cross section model after fitting: $\mathrm{\hat{\sigma}}^{\mathcal{A-E}} = \hat{\mathrm{N}}^{\mathcal{A-E}} \times \mathrm{\sigma^{\mathcal{A-E}}_{0}}$,
\noindent where $\mathrm{\sigma}_0 = \mathrm{\sigma_{CSMS}}$ for this study, and $\hat{\mathrm{N}}^{\mathcal{A-E}}$ are the best fit normalizations.
This method captures potential deviations from $\mathrm{\sigma}_0$ as a function of neutrino energy across $\mathcal{A-E}$, while retaining the energy dependence of the reference prediction within each region. 

\textit{Results}--- The neutrino--nucleon deep-inelastic scattering cross section is measured in five neutrino-energy intervals spanning \SI{750}{\giga\electronvolt} to \SI{10}{\peta\electronvolt}. The piecewise normalization approach enables testing the measured energy dependence of the cross section, rather than only a single overall normalization. This study is the first result using atmospheric neutrinos to probe this energy dependence of the neutrino cross section below \SI{20}{\tera\electronvolt}. Table~\ref{tab:results} reports the best-fit cross sections at the logarithmic center of each energy region together with their 68\% confidence intervals. For regions $\mathcal{D}$ and $\mathcal{E}$, the uncertainty is largely driven by statistical effects. 

Fitting the Cascade and Track samples together is central to the substantial gains in sensitivity over previous analyses, particularly in the TeV range. Fitting a Track-only sample, with synthetically increased event statistics to match the gain from including the Cascade sample, returns weaker constraints than the Track+Cascade combination. This indicates that the combination performs better than simply decreasing the statistical uncertainty from additional livetime. The results reported in Table~\ref{tab:results} therefore encode contributions from $\nu_e,\nu_\mu,\nu_\tau$ CC and NC interactions, the significance of which vary between $\mathcal{A}$--$\mathcal{E}$.

As presented in Fig.~\ref{fig:results}, the measured cross section is consistent with the Standard Model over four orders of magnitude in neutrino energy, with no statistically significant deviations.
Likewise, no significant enhancement of the cross section is observed, which could appear as a signature of several beyond-the-Standard-Model scenarios~\cite{snowmass, leptoquark, hese_pub, extra_dim, Huang_2022, leptoquark_wp}.

Earth attenuation provides sensitivity to the cross section beyond the interaction rate alone, constraining key systematic uncertainties --- most notably the atmospheric flux normalization and spectral shape, which are left free in the fit. This \textit{in-situ} constraint has a significant impact on the measurement's performance. Even in region $\mathcal{A}$, where attenuation is weakest, attenuation reduces the expected uncertainty from 13\% to the 8\% reported here.

The highly asymmetric lower bound in $\mathcal{E}$ reveals an inflection point in the cross section: $\mathrm{\sigma}^{\mathcal{E}}/E_\nu \geq 0.0258$\,$\times$\,10$^{-38}$\,cm$^{2}$/GeV (99.5\% confidence). As discussed in Fig.~\ref{fig:method}, decreasing $\mathrm{\sigma}$ quickly increases the expectation, such that the PeV neutrino flux through the Earth is no longer sufficiently attenuated to be consistent with the lack of observed up-going events in the 10-year sample. Similar construction of a tightly constrained lower-bound on the cross section above \SI{10}{\peta\electronvolt} may open future studies into unexplored phase space for neutrino interaction physics, despite a lack of events recorded by contemporary experiments.

\begin{table}[ht]
    \caption{$\sigma_\mathrm{CC+NC}(\frac{\nu+\bar{\nu}}{2})$ central values evaluated at the centers of each bin per neutrino energy ($E_{\nu}$). $1\mathrm{\sigma}$ CI uncertainties are derived from 1D profile likelihood scans, assuming applicability of Wilks' theorem. The PeV-scale cross section lower-bound is strongly constrained despite relatively few events observed in data -- decreasing the cross section rapidly enhances up-going event rates, while the upper-bound remains only loosely constrained. 2D likelihood contours are shown in the End Matter.}
    \begin{tabular}{c | c c c}
        \hline
        \hline
        \vspace{0.2cm}
        Region & $E_{\mathrm{\nu}}$ & $\mathrm{\sigma}/E_{\mathrm{\nu}} [10^{-38}$ cm$^{2}$/GeV] & $1\mathrm{\sigma}$ CI [\%] \\
        \hline
         $\mathcal{A}$ & \SI{1.5}{\tera\electronvolt} & 0.658 & [+8\%, $-$8\%] \\
         $\mathcal{B}$ & \SI{7.7}{\tera\electronvolt} & 0.445 & [+6\%, $-$5\%]\\
         $\mathcal{C}$ & \SI{63}{\tera\electronvolt} & 0.254 & [+9\%, $-$5\%]\\
         $\mathcal{D}$ & \SI{510}{\tera\electronvolt} & 0.131 & [+30\%, $-$30\%]\\
         $\mathcal{E}$ & \SI{3.6}{\peta\electronvolt} & 0.0291 & [+45\%, $-$7\%]\\
         \hline
         \hline
    \end{tabular}
    \label{tab:results}
\end{table}

\textit{Nuisance parameters}--- Nuisance parameters reflect uncertainties broadly covering knowledge of the flux, detector, and backgrounds. For the atmospheric flux, shape uncertainties are injected through modifying $\pi$ and $K$ meson content~\cite{barr_params}, while the broken power-law astrophysical flux parameters have only wide and flat bounding priors applied. 

Atmospheric neutrinos accompanied by muons from the same air shower are rejected in the Cascade selection --- the energy- and zenith-dependent acceptance is modeled~\cite{nuveto,selfveto1,selfveto2} and implemented as in Ref.~\cite{combined_fit_prl}.
Contributions from background atmospheric muons~\cite{corsika} are included in their respective event sample histograms, derived from dedicated simulations~\cite{jsv_thesis}. The normalization of the muon flux is described by a single fitted parameter.

Two classes of detector systematics are recognized. The first modifies the optical properties of the bulk Antarctic ice, including variation of the scattering and absorption lengths relative to the latest baseline model~\cite{ice_tilt,ftp_ice}. The second modifies the response of the optical modules~\cite{hole_ice}. Correlations are captured by simulating many ``universes'' with modified discrete realizations of each parameter~\cite{snowstorm}.
Compared to~\cite{hese_xsec}, this study uses both an improved baseline ice model, and a more detailed treatment of the optical module angular acceptance.

The inelasticity distribution is assumed to be given by the CSMS~\cite{csms} calculation and is kept constant across all $\mathrm{\sigma_i}$. During construction of the analysis, global $\pm10\%$ modifications to the simulated inelasticity distribution were injected as alternative hypotheses to cover model uncertainties~\cite{inelasticity} --- the impact was found to be much smaller than the associated measurement uncertainties (less than 1\% in regions $\mathcal{A-C}$, less than 3\% in regions $\mathcal{D}$ and $\mathcal{E}$).

\textit{Model comparisons}--- Differences in contemporary Standard Model calculations of the DIS cross section over the energy range in the Letter are largely driven by their perturbative QCD and electro-weak treatments, and choice of input measurements of PDFs. The measured energy dependence therefore provides an experimental observable through which these theoretical differences can be assessed.

Compatibility of this measurement with some available Standard Model calculations is quantified by fixing $\mathrm{{N}}^{\mathcal{A-E}}$ to the corresponding predictions of CSMS~\cite{csms} and WCG~\cite{weigel}. The likelihood fit is repeated for each calculation. Relative to the best-fit solution, the resulting likelihood changes correspond to $p_{\mathrm{CSMS}}=4.5\%$ ($-2\Delta \mathrm{LLH}=11.30$) and $p_{\mathrm{WCG}}=7.1\%$ ($-2\Delta \mathrm{LLH}=10.16$), assuming $\mathcal{N}_{\mathrm{DOF}}=5$. The present measurement is thus compatible with both calculations and does not yet distinguish between their predicted energy dependencies. We note there are other recent calculations of the neutrino cross section as well~\cite{nnsfnu, ncteq} to which our conclusion also applies.

\newcolumntype{C}[1]{>{\centering\arraybackslash}m{#1}}

\textit{Outlook}--- Measurements of the neutrino--nucleon deep-inelastic scattering from neutrino telescopes in the TeV--PeV regime are approaching sensitivities where differences among contemporary Standard Model calculations become experimentally interesting. This establishes the complementarity between accelerator-based and neutrino-telescope measurements, reinforcing neutrino telescopes' position in probing the Standard Model at the highest energies.

Concretely, improvements in atmospheric neutrino flux predictions using data-driven calculations such as \texttt{DAEMONFLUX}~\cite{daemon_flux}, together with improved detector calibration from the IceCube Upgrade~\cite{upgrade_prd,ug_flashers,pocam}, will reduce dominant experimental and modeling uncertainties. Increasing experimental precision will improve sensitivity to the theoretical inputs entering modern Standard Model cross-section calculations, including PDFs, perturbative QCD treatments, and nuclear-dependent effects~\cite{shadowing}.

At PeV energies and above, current-generation detectors are limited by a lack of data. Future high-statistics observations enabled by next-generation experiments~\cite{snowmass, gen2_tdr, tambo} will test interaction models in currently unexplored kinematic regimes valuable for searches at the highest energies~\cite{KM3NeT:2025npi}.

\textit{Author Contributions}--- The work presented in this article is based on significant contributions by Colton Hill. It is based on data collected by the IceCube Collaboration who designed, constructed, and now operates the the IceCube Neutrino Observatory. Data processing and calibration, Monte Carlo simulations of the detector and of theoretical models, and preparation and validation of the data samples were carried out through coordinated efforts across the collaboration. The collaboration approved the scientific results and was involved in preparing the manuscript.

\begin{acknowledgments}
\textit{Acknowledgments}--- The authors gratefully acknowledge the support from the following agencies and institutions:
USA {\textendash} U.S. National Science Foundation-Office of Polar Programs,
U.S. National Science Foundation-Physics Division,
U.S. National Science Foundation-EPSCoR,
U.S. National Science Foundation-Office of Advanced Cyberinfrastructure,
Wisconsin Alumni Research Foundation,
Center for High Throughput Computing (CHTC) at the University of Wisconsin{\textendash}Madison,
Open Science Grid (OSG),
Partnership to Advance Throughput Computing (PATh),
Advanced Cyberinfrastructure Coordination Ecosystem: Services {\&} Support (ACCESS),
Frontera and Ranch computing project at the Texas Advanced Computing Center,
U.S. Department of Energy-National Energy Research Scientific Computing Center,
Particle astrophysics research computing center at the University of Maryland,
Michigan State University,
Astroparticle physics computational facility at Marquette University,
NVIDIA Corporation,
and Google Cloud Platform;
Belgium {\textendash} Funds for Scientific Research (FRS-FNRS and FWO),
FWO Odysseus and Big Science programmes,
and Belgian Federal Science Policy Office (Belspo);
Germany {\textendash} Bundesministerium f{\"u}r Forschung, Technologie und Raumfahrt (BMFTR),
Deutsche Forschungsgemeinschaft (DFG),
Helmholtz Alliance for Astroparticle Physics (HAP),
Initiative and Networking Fund of the Helmholtz Association,
Deutsches Elektronen Synchrotron (DESY),
and High Performance Computing cluster of the RWTH Aachen;
Sweden {\textendash} Swedish Research Council,
Swedish Polar Research Secretariat,
Swedish National Infrastructure for Computing (SNIC),
and Knut and Alice Wallenberg Foundation;
European Union {\textendash} EGI Advanced Computing for research;
Australia {\textendash} Australian Research Council;
Canada {\textendash} Natural Sciences and Engineering Research Council of Canada,
Calcul Qu{\'e}bec, Compute Ontario, Canada Foundation for Innovation, WestGrid, and Digital Research Alliance of Canada;
Denmark {\textendash} Villum Fonden, Carlsberg Foundation, and European Commission;
New Zealand {\textendash} Marsden Fund;
Japan {\textendash} Japan Society for Promotion of Science (JSPS), Ministry of Education, Culture, Sports, Science and Technology (MEXT), and Institute for Global Prominent Research (IGPR) of Chiba University;
Korea {\textendash} National Research Foundation of Korea (NRF);
Switzerland {\textendash} Swiss National Science Foundation (SNSF).

\textit{Data availability}--- The results reported in Table~\ref{tab:results} are included as part of the publication. Wider data releases are regularly released by the IceCube Collaboration.

\end{acknowledgments}

\bibliography{biblio}

@phdthesis{jsv_thesis,
    author = {van Santen, J.},
    title = "{Neutrino Interactions in IceCube above 1 TeV Constraints on Atmospheric Charmed-Meson Production and Investigation of the Astrophysical Neutrino Flux with 2 Years of IceCube Data taken 2010-2012}",
    school = {University of Wisconsin, Madison},
    year = 2014
}

@misc{coopersarkar2026heralowx,
      title="{HERA at low-x}", 
      author={A M Cooper-Sarkar and P R Newman},
      year={2026},
      eprint={2610.26393},
      archivePrefix={arXiv},
      _primaryClass={hep-ph},
      _url={https://arxiv.org/abs/2610.26393}, 
}

@article{Gonzalez_Garcia_2008,
   title = "{Radiography of Earth's Core and Mantle with Atmospheric Neutrinos}",
   author = {Gonzalez-Garcia, M. C. and Halzen, F. and Maltoni, M. and Tanaka, H. K. M.},
   journal = {Phys. Rev. Lett.},
   volume = {100},
   pages = {061802},
   year = {2008},
   _number = {6},
   _ISSN = {1079-7114},
   _doi = {10.1103/physrevlett.100.061802},
   _url = {http://dx.doi.org/10.1103/PhysRevLett.100.061802},
   _publisher = {American Physical Society (APS)},
}

@article{galactic_plane,
   title = {Observation of high-energy neutrinos from the {G}alactic plane},
   author = {Abbasi, R. and others},
   journal = {Science},
   volume = {380},
   pages = {1338--1343},
   year = {2023},
   _number = {6652},
   _ISSN = {1095-9203},
   _doi = {10.1126/science.adc9818},
   _url = {http://dx.doi.org/10.1126/science.adc9818},
   _publisher = {American Association for the Advancement of Science (AAAS)},
   _month = jun,
}

@article{ehe,
  title = "{Search for Extremely-High-Energy Neutrinos and First Constraints on the Ultrahigh-Energy Cosmic-Ray Proton Fraction with IceCube}",
  author = {Abbasi, R. and others},
  journal = {Phys. Rev. Lett.},
  volume = {135},
  pages = {031001},
  year = {2025},
  _issue = {3},
  _numpages = {12},
  _month = {Jul},
  _publisher = {American Physical Society},
  _doi = {10.1103/PhysRevLett.135.031001},
  _url = {https://link.aps.org/doi/10.1103/PhysRevLett.135.031001}
}

@article{pone,
   title = {The {P}acific {O}cean {N}eutrino {E}xperiment},
   author = {Agostini, M. and others},
   journal = {Nature Astron.},
   volume = {4},
   pages = {913--915},
   year = {2020},
   _number = {10},
   _ISSN = {2397-3366},
   _doi = {10.1038/s41550-020-1182-4},
   _url = {http://dx.doi.org/10.1038/s41550-020-1182-4},
   _publisher = {Springer Science and Business Media LLC},
   _month = sep,
}

@article{km3net,
   title = "{Astronomy potential of KM3NeT/ARCA}",
   author = {Aiello, S. and others},
   journal = {Eur. Phys. J. C},
   volume = {84},
   pages = {885},
   year = {2024},
   _number = {9},
   _DOI = {10.1140/epjc/s10052-024-13137-2},
}

@article{glashow_theory,
  title = {Resonant Scattering of Antineutrinos},
  author = {Glashow, S. L.},
  journal = {Phys. Rev.},
  volume = {118},
  pages = {316--317},
  year = {1960},
  _numpages = {0},
  _month = {Apr},
  _publisher = {American Physical Society},
  _doi = {10.1103/PhysRev.118.316},
  _url = {https://link.aps.org/doi/10.1103/PhysRev.118.316}
}

@article{baikal,
   title = "{Baikal-GVD: status and prospects}",
   author = {Avrorin, A. D. and others},
   journal = {EPJ Web Conf.},
   volume = {191},
   pages = {01006},
   year = {2018},
   _eprint = {1808.10353},
   _archivePrefix = {arXiv},
   _primaryClass = {astro-ph.IM},
   _url = {https://arxiv.org/abs/1808.10353},
}

@article{i3_energy_reco,
   title = "{Energy reconstruction methods in the IceCube neutrino telescope}",
   author = {Aartsen, M. G. and others},
   journal = {J. Instrum.},
   volume = {9},
   pages = {P03009 (2014)},
   year = {2014},
   _number = {03},
   _doi = {10.1088/1748-0221/9/03/p03009},
   _url = {http://dx.doi.org/10.1088/1748-0221/9/03/P03009},
   _publisher = {IOP Publishing},
   _month = Mar,
}

@article{i3_muon_reco,
   title = "{An improved method for measuring muon energy using the truncated mean of dE/dx}",
   author = {Abbasi, R. and others},
   journal = {Nucl. Instrum. Methods Phys. Res., Sect. A},
   volume = {703},
   pages = {190--198},
   year = {2013},
   _doi = {10.1016/j.nima.2012.11.081},
   _url = {http://dx.doi.org/10.1016/j.nima.2012.11.081},
   _publisher = {Elsevier BV},
   _month = Mar,
}

@article{i3_starting,
   title = {Characterization of the astrophysical diffuse neutrino flux using starting track events in IceCube},
   author = {Abbasi, R. and others},
   journal = {Phys. Rev. D},
   volume = {110},
   pages = {022001},
   year = {2024},
   _number = {2},
   _doi = {10.1103/physrevd.110.022001},
   _url = {http://dx.doi.org/10.1103/PhysRevD.110.022001},
   _publisher = {American Physical Society (APS)},
   _month = July,
}

@article{trident,
    author = {Ye, Z. P. and others},
    _collaboration = {TRIDENT},
    title = "{A multi-cubic-kilometre neutrino telescope in the western Pacific Ocean}",
    journal = {Nature Astron.},
    volume = {7},
    pages = {1497--1505},
    year = {2023},
    _number = {12},
    _eprint = {2207.04519},
    _archivePrefix = {arXiv},
    _primaryClass = {astro-ph.HE},
    _doi = {10.1038/s41550-023-02087-6},
}

@misc{tambo,
      title = "{TAMBO: A Deep-Valley Neutrino Observatory}",
      author = {Arg\"{u}elles, C. A. and others},
      year = {2025},
      eprint = {2507.08070},
      archivePrefix = {arXiv},
      _primaryClass = {astro-ph.HE},
      _url = {https://arxiv.org/abs/2507.08070},
}

@book{dis_book,
   title = "{Deep Inelastic Scattering}",
   author = {Devenish, R. and Cooper-Sarkar, A.},
   publisher = {Oxford University Press},
   address = {Oxford},
   year = {2003},
   _DOI = {10.1093/acprof:oso/9780198506713.001.0001},
}

@article{nutev,
   title = "{Precise measurement of neutrino and antineutrino differential cross sections}",
   author = {Tzanov, M. and others},
   journal = {Phys. Rev. D},
   volume = {74},
   pages = {012008},
   year = {2006},
   _numpages = {16},
   _doi = {10.1103/physrevd.74.012008},
   _url = {http://dx.doi.org/10.1103/PhysRevD.74.012008},
   _publisher = {American Physical Society (APS)},
}

@article{csms,
   title = "{The high energy neutrino cross-section in the {S}tandard {M}odel and its uncertainty}",
   author = {Cooper-Sarkar, A. and Mertsch, P. and Sarkar, S.},
   journal = {J. High Energy Phys.},
   volume = {2011},
   pages = {042 (2011)},
   _year = {2011},
   _doi = {10.1007/JHEP08(2011)042},
   _url = {http://dx.doi.org/10.1007/JHEP08(2011)042},
   _publisher = {Springer Science and Business Media LLC},
}

@article{combined_fit_prl,
  title = "{Evidence for a Spectral Break or Curvature in the Spectrum of Astrophysical Neutrinos from 5 TeV to 10 PeV}",
  author = {Abbasi, R. and others},
  journal = {Phys. Rev. Lett.},
  volume = {136},
  pages = {121002},
  year = {2026},
  _issue = {12},
  _numpages = {10},
  _collaboration = {IceCube Collaboration},
  _doi = {10.1103/2gh9-d4q7},
  _url = {https://link.aps.org/doi/10.1103/2gh9-d4q7}
}

@article{combined_fit_prd,
  title = "{Improved measurements of the TeV-PeV extragalactic neutrino spectrum from joint analyses of IceCube tracks and cascades}",
  author = {Abbasi, R. and others},
  journal = {Phys. Rev. D},
  volume = {113},
  pages = {062002},
  year = {2026},
  _issue = {6},
  _numpages = {37},
  _collaboration = {IceCube Collaboration},
  _doi = {10.1103/4n6v-r7n4},
  _url = {https://link.aps.org/doi/10.1103/4n6v-r7n4}
}

@article{hese_pub,
  title = "{Extracting the Energy-Dependent Neutrino-Nucleon Cross Section above 10 TeV Using IceCube Showers}",
  author = {Bustamante, M. and Connolly, A.},
  journal = {Phys. Rev. Lett.},
  volume = {122},
  pages = {041101},
  year = {2019},
  _issue = {4},
  _numpages = {9},
  _month = {Jan},
  _publisher = {American Physical Society},
  _doi = {10.1103/PhysRevLett.122.041101},
  _url = {https://link.aps.org/doi/10.1103/PhysRevLett.122.041101}
}

@article{nnsfnu,
   title = "{Neutrino structure functions from GeV to EeV energies}",
   author = {Candido, A. and others},
   journal = {J. High Energy Phys.},
   volume = {2023},
   pages = {149 (2023)},
   _year = {2023},
   _doi = {10.1007/JHEP05(2023)149},
   _url = {http://dx.doi.org/10.1007/JHEP05(2023)149},
   _publisher = {Springer Science and Business Media LLC},
}

@article{weigel,
  title = "{Cross sections and inelasticity distributions of high-energy neutrino deep inelastic scattering}",
  author = {Weigel, Philip L. R. and Conrad, Janet M. and Garcia-Soto, Alfonso},
  journal = {Phys. Rev. D},
  volume = {111},
  pages = {043044},
  year = {2025},
  _issue = {4},
  _numpages = {25},
  _month = {Feb},
  _publisher = {American Physical Society},
  _doi = {10.1103/PhysRevD.111.043044},
  _url = {https://link.aps.org/doi/10.1103/PhysRevD.111.043044}
}

@article{i3_xsec,
    author = {Aartsen, M. G. and others},
    title = "{Measurement of the multi-TeV neutrino interaction cross-section with IceCube using Earth absorption}",
    journal = {Nature},
    volume = {551},
    pages = {596--600},
    year = {2017},
    _doi = {10.1038/nature24459},
    _url = {https://doi.org/10.1038/nature24459},
    _date = {2017/11/01},
    _date-added = {2025-05-12 22:06:52 +0900},
    _date-modified = {2025-05-12 22:06:52 +0900},
    _id = {Aartsen2017},
    _isbn = {1476-4687},
    _bdsk-url-1 = {https://doi.org/10.1038/nature24459}
}

@article{inelasticity,
   title = "{Measurements using the inelasticity distribution of multi-TeV neutrino interactions in IceCube}",
   author = "{Aartsen, M. G. and others}",
   journal = {Phys. Rev. D},
   volume = {99},
   pages = {032004},
   year = {2019},
   _numpages = {20},
   _doi = {10.1103/physrevd.99.032004},
   _url = {http://dx.doi.org/10.1103/PhysRevD.99.032004},
   _publisher = {American Physical Society (APS)},
}

@article{hese_xsec,
   title = "{Measurement of the high-energy all-flavor neutrino-nucleon cross section with {I}ce{C}ube}",
   author = {Abbasi, R. and others},
   journal = {Phys. Rev. D},
   volume = {104},
   pages = {022001},
   year = {2021},
   _numpages = {11},
   _doi = {10.1103/physrevd.104.022001},
   _url = {http://dx.doi.org/10.1103/PhysRevD.104.022001},
   _publisher = {American Physical Society (APS)},
}

@article{barr_params,
   title = "{Uncertainties in atmospheric neutrino fluxes}",
   author = {Barr, G. D. and Robbins, S. and Gaisser, T. K. and Stanev, T.},
   journal = {Phys. Rev. D},
   volume = {74},
   pages = {094009},
   year = {2006},
   _numpages = {14},
   _doi = {10.1103/physrevd.74.094009},
   _url = {http://dx.doi.org/10.1103/PhysRevD.74.094009},
   _publisher = {American Physical Society (APS)},
}

@article{daemon_flux,
    author = "Ya\~nez, Juan Pablo and Fedynitch, Anatoli",
    title = "{Data-driven muon-calibrated neutrino flux}",
    journal = {Phys. Rev. D},
    volume = {107},
    pages = {123037},
    year = {2023},
    _number = {12},
    _archivePrefix = {arXiv},
    _primaryClass = {hep-ph},
    _doi = {10.1103/PhysRevD.107.123037},
}

@article{lhapdf,
   title = "{LHAPDF6: parton density access in the LHC precision era}",
   author = {Buckley, A. and others},
   journal = {Eur. Phys. J. C},
   volume = {75},
   pages = {132},
   year = {2015},
   _number = {3},
   _ISSN = {1434-6052},
   _doi = {10.1140/epjc/s10052-015-3318-8},
   _url = {http://dx.doi.org/10.1140/epjc/s10052-015-3318-8},
   _publisher = {Springer Science and Business Media LLC},
   _month = Mar,
}

@misc{extra_dim,
      title = "{Searching for Extra Dimensions and Copies of the Standard Model with IceCube}",
      author = {Abbasi, R. and others},
      year = {2026},
      _eprint = {2608.29746},
      _archivePrefix = {arXiv},
      _primaryClass = {hep-ex},
      _url = {https://arxiv.org/abs/2608.29746},
}

@article{icecube_prompt,
   title = "{Constraining the Prompt Atmospheric Neutrino Flux combining IceCube's Cascade and Track samples}",
   author = {R. Abbasi and others},
   journal = {Eur. Phys. J. C},
   volume = {86},
   pages = {814},
   year = {2026},
   _DOI = {10.1140/epjc/s10052-026-15632-0},
}

@article{prem,
   title = "{Preliminary reference Earth model}",
   author = {Dziewonski, A. M. and Anderson, D. L.},
   journal = {Phys. Earth Planet. Inter.},
   volume = {25},
   pages = {297--356},
   year = {1981},
   _doi = {10.1016/0031-9201(81)90046-7},
   _url = {https://www.sciencedirect.com/science/article/pii/0031920181900467},
}

@article{shadowing,
   title = "{Nuclear effects in high-energy neutrino interactions}",
   author = {Klein, S. R. and Robertson, S. A. and Vogt, R.},
   journal = {Phys. Rev. C},
   volume = {102},
   pages = {015808},
   year = {2020},
   _numpages = {14},
   _doi = {10.1103/physrevc.102.015808},
   _url = {http://dx.doi.org/10.1103/PhysRevC.102.015808},
   _publisher = {American Physical Society (APS)},
}

@article{osc_at_earth,
   title = "{Detecting $\nu_{\tau}$ oscillations at PeV energies}",
   author = {Learned, J. G. and Pakvasa, S.},
   journal = {Astropart. Phys.},
   volume = {3},
   pages = {267--274},
   year = {1995},
   _number = {3},
   _ISSN = {0927-6505},
   _doi = {10.1016/0927-6505(94)00043-3},
   _url = {https://www.sciencedirect.com/science/article/pii/0927650594000433},
}

@article{quigg,
   title = "{Neutrino interactions at ultrahigh energies}",
   author = {Gandhi, R. and Quigg, C. and Reno, M. H. and Sarcevic, I.},
   journal = {Phys. Rev. D},
   volume = {58},
   pages = {093009},
   year = {1998},
   _number = {9},
   _ISSN = {1089-4918},
   _doi = {10.1103/physrevd.58.093009},
   _url = {http://dx.doi.org/10.1103/PhysRevD.58.093009},
   _publisher = {American Physical Society (APS)},
   _month = Sept,
}

@misc{paakkinen2026,
      title="{Nuclear parton distributions and nuclear shadowing}", 
      author={Petja Paakkinen and Vadim Guzey},
      year={2026},
      eprint={2606.08830},
      archivePrefix={arXiv},
      _primaryClass={hep-ph},
      _url={https://arxiv.org/abs/2606.08830}, 
}

@article{ncteq,
  title = "{New CTEQ global analysis of quantum chromodynamics with high-precision data from the LHC}",
  author = {Hou, Tie-Jiun and others},
  journal = {Phys. Rev. D},
  volume = {103},
  pages = {014013},
  year = {2021},
  _issue = {1},
  _numpages = {89},
  _month = {Jan},
  _publisher = {American Physical Society},
  _doi = {10.1103/PhysRevD.103.014013},
  _url = {https://link.aps.org/doi/10.1103/PhysRevD.103.014013}
}

@Article{ftp_ice,
   title = "{In situ estimation of ice crystal properties at the South Pole using LED calibration data from the IceCube Neutrino Observatory}",
   author = {Abbasi, R. and others},
   journal = {Cryosphere},
   volume = {18},
   pages = {75--102},
   year = {2024},
   _number = {1},
   _URL = {https://tc.copernicus.org/articles/18/75/2024/},
   _DOI = {10.5194/tc-18-75-2024}
}

@article{leptoquark_wp,
   title = "{Physics of leptoquarks in precision experiments and at particle colliders}",
   author = {Do\v{r}sner, I. and Fajfer, S. and Greljo, A. and Kamenik, J.F. and Ko\v{s}nik, N.},
   journal = {Phys. Rep.},
   volume = {641},
   pages = {1--68},
   year = {2016},
   _ISSN = {0370-1573},
   _doi = {10.1016/j.physrep.2016.06.001},
   _url = {http://dx.doi.org/10.1016/j.physrep.2016.06.001},
   _publisher = {Elsevier BV},
   _month = June,
}

@article{Abbasi_2024,
_doi = {10.1088/1748-0221/19/06/P06026},
_url = {https://doi.org/10.1088/1748-0221/19/06/P06026},
year = {2024},
month = {jun},
publisher = {IOP Publishing},
volume = {19},
number = {06},
pages = {P06026 (2024)},
author = {Abbasi, R. and others},
title = "{Improved modeling of in-ice particle showers for IceCube event reconstruction}",
journal = {J. Instrum.},
}

@article{Connolly_2011,
   title = "{Calculation of high energy neutrino-nucleon cross sections and uncertainties using the Martin-Stirling-Thorne-Watt parton distribution functions and implications for future experiments}",
   author = {Connolly, A. and Thorne, R. S. and Waters, D.},
   journal = {Phys. Rev. D},
   volume = {83},
   pages = {113009},
   year = {2011},
   _number = {11},
   _ISSN = {1550-2368},
   _doi = {10.1103/physrevd.83.113009},
   _url = {http://dx.doi.org/10.1103/PhysRevD.83.113009},
   _publisher = {American Physical Society (APS)},
   _month = June,
}

@article{hole_ice,
   title = "{A model independent parametrization of the optical properties of the refrozen IceCube drill holes}",
   author = {Eller, P. and Rongen, M.},
   journal = {PoS},
   volume = {ICRC2023},
   pages = {1034},
   year = {2023},
   _eprint = {2307.15298},
   _archivePrefix = {arXiv},
   _url = {https://arxiv.org/abs/2307.15298},
}

@article{fsr,
  title = "{Final state radiation from high and ultrahigh energy neutrino interactions}",
  author = {Plestid, R. and Zhou, B.},
  journal = {Phys. Rev. D},
  volume = {111},
  pages = {043007},
  year = {2025},
  _numpages = {15},
  _doi = {10.1103/PhysRevD.111.043007},
  _url = {https://link.aps.org/doi/10.1103/PhysRevD.111.043007}
}

@incollection{Klein:2020chapter,
    author    = "Klein, Spencer R.",
    title     = "{Probing high-energy interactions of atmospheric and astrophysical neutrinos}",
    booktitle = "{Probing Particle Physics with Neutrino Telescopes}",
    editor    = "P{\'e}rez de los Heros, Carlos",
    publisher = "World Scientific",
    address   = "Singapore",
    year      = "2020",
    chapter   = "4",
    doi       = "10.1142/9789813275027_0004",
    eprint    = "1906.02221",
    archivePrefix = "arXiv",
    primaryClass  = "astro-ph.HE"
}

@inproceedings{IceCube:2021ICRC1158,
    author    = "Robertson, Sally and {IceCube Collaboration}",
    title     = "{Measuring the Neutrino Cross Section Using 8 years of Upgoing Muon Neutrinos Observed with IceCube}",
    booktitle = "{Proceedings of the 37th International Cosmic Ray Conference (ICRC2021)}",
    series    = "PoS",
    volume    = "ICRC2021",
    pages     = "1158",
    year      = "2021",
    doi       = "10.22323/1.395.1158"
}

@article{faser_new,
  title = "{First Measurement of the Muon Neutrino Interaction Cross Section and Flux as a Function of Energy at the LHC with FASER}",
  author = {Abraham, Roshan Mammen and others},
  journal = {Phys. Rev. Lett.},
  volume = {134},
  pages = {211801},
  year = {2025},
  _issue = {21},
  _numpages = {11},
  _month = {May},
  _publisher = {American Physical Society},
  _collaboration = {FASER Collaboration},
  _doi = {10.1103/PhysRevLett.134.211801},
  _url = {https://link.aps.org/doi/10.1103/PhysRevLett.134.211801}
}

@article{i3_detector,
  author  = {Aartsen, M. G. and others},
  title   = "{The IceCube Neutrino Observatory: Instrumentation and Online Systems}",
  journal = {J. Instrum.},
  volume  = {12},
  pages   = {P03012 (2017)},
  year    = {2017},
  _number = {03},
  _doi    = {10.1088/1748-0221/12/03/P03012}
}

@techreport{corsika,
    author = "Heck, D. and Knapp, J. and Capdevielle, J. N. and Schatz, G. and Thouw, T.",
    title = "{\textsc{CORSIKA}: A Monte Carlo code to simulate extensive air showers}",
    institution = {Universit\"{a}t Karlsruhe},
    number = {FZKA-6019},
    year = "1998"
}

@article{leptoquark,
   title = "{Leptoquarks signals in KM3 neutrino telescopes}",
   author = {Romero, I. and Sampayo, O. A.},
   journal = {J. High Energy Phys.},
   volume = {2009},
   pages = {111 (2009)},
   _year = {2009},
   _number = {05},
   _doi = {10.1088/1126-6708/2009/05/111},
   _url = {https://doi.org/10.1088/1126-6708/2009/05/111},
   _publisher = {},
}

@article{i3_dom,
   title = "{The IceCube data acquisition system: Signal capture, digitization, and timestamping}",
   author = {Abbasi, R. and others},
   journal = {Nucl. Instrum. Methods Phys. Res., Sect. A},
   volume = {601},
   pages = {294--316},
   year = {2009},
   _number = {3},
   _ISSN = {0168-9002},
   _doi = {10.1016/j.nima.2009.01.001},
   _url = {https://www.sciencedirect.com/science/article/pii/S0168900209000084},
}

@article{i3_tracks,
   title = "{Improved Characterization of the Astrophysical Muon--neutrino Flux with 9.5 Years of IceCube Data}",
   author = {Abbasi, R. and others},
   journal = {Astrophys. J.},
   volume = {928},
   pages = {50},
   year = {2022},
   _number = {1},
   _doi = {10.3847/1538-4357/ac4d29},
   _url = {https://doi.org/10.3847/1538-4357/ac4d29},
   _publisher = {The American Astronomical Society},
}

@article{i3_cascades,
  title = "{Characteristics of the Diffuse Astrophysical Electron and Tau Neutrino Flux with Six Years of IceCube High Energy Cascade Data}",
  author = {Aartsen, M. G. and others},
  journal = {Phys. Rev. Lett.},
  volume = {125},
  pages = {121104},
  year = {2020},
  _issue = {12},
  _numpages = {10},
  _collaboration = {IceCube Collaboration},
  _publisher = {American Physical Society},
  _doi = {10.1103/PhysRevLett.125.121104},
  _url = {https://link.aps.org/doi/10.1103/PhysRevLett.125.121104}
}

@article{leptoninjector,
   title = "{LeptonInjector and LeptonWeighter: A neutrino event generator and weighter for neutrino observatories}",
   author = {Abbasi, R. and others},
   journal = {Comput. Phys. Commun.},
   volume = {266},
   pages = {108018},
   year = {2021},
   _ISSN = {0010-4655},
   _doi = {10.1016/j.cpc.2021.108018},
   _url = {https://www.sciencedirect.com/science/article/pii/S0010465521001302},
}

@article{nusquids,
   title = "{nuSQuIDS: A toolbox for neutrino propagation}",
   author = {Arg\"{u}elles, C. A. and Salvado, J. and Weaver, C. N.},
   journal = {Comput. Phys. Commun.},
   volume = {277},
   pages = {108346},
   year = {2022},
   _ISSN = {0010-4655},
   _doi = {10.1016/j.cpc.2022.108346},
   _url = {https://www.sciencedirect.com/science/article/pii/S0010465522000649},
}

@article{tau_regen,
   title = "{Propagation of $\tau$-neutrinos and $\tau$-leptons through the Earth and their detection in underwater/ice neutrino telescopes}",
   author = {Bugaev, E. and Montaruli, T. and Shlepin, Y. and Sokalski, I.},
   journal = {Astropart. Phys.},
   volume = {21},
   pages = {491--509},
   year = {2004},
   _number = {5},
   _ISSN = {0927-6505},
   _doi = {10.1016/j.astropartphys.2004.03.002},
   _url = {https://www.sciencedirect.com/science/article/pii/S0927650504000544},
}

@article{mceq,
    author = {Fedynitch, A. and Engel, R. and Gaisser, T. K. and Riehn, F. and Stanev, T.},
    title = "{Calculation of conventional and prompt lepton fluxes at very high energy}",
    journal = {EPJ Web Conf.},
    volume = {99},
    pages = {08001},
    year = {2015}
}

@article{h3a,
   title = {Spectrum of cosmic-ray nucleons, kaon production, and the atmospheric muon charge ratio},
   author = {Gaisser, T. K.},
   journal = {Astropart. Phys.},
   volume = {35},
   pages = {801--806},
   year = {2012},
   _number = {12},
   _ISSN = {0927-6505},
   _doi = {10.1016/j.astropartphys.2012.02.010},
   _url = {https://www.sciencedirect.com/science/article/pii/S0927650512000497},
}

@article{snowmass,
    author = {Ackermann, M. and others},
    title = "{High-energy and ultra-high-energy neutrinos: A Snowmass white paper}",
    journal = {J. High Energy Astrophys.},
    volume = {36},
    pages = {55--110 (2022)},
    year = {2022},
    _doi = {10.1016/j.jheap.2022.08.001},
    _archivePrefix = {arXiv},
    _eprint = {2203.08096},
    _primaryClass = {hep-ph},
    _month = nov,
    _keywords = {High Energy Physics - Phenomenology, Astrophysics - High Energy Astrophysical Phenomena, High Energy Physics - Experiment},
    _adsurl = {https://ui.adsabs.harvard.edu/abs/2022JHEAp..36...55A},
    _adsnote = {Provided by the SAO/NASA Astrophysics Data System}
}

@article{Huang_2022,
   title = "{Probing new physics at future tau neutrino telescopes}",
   author = {Huang, G. and Jana, S. and Lindner, M. and Rodejohann, W.},
   journal = {J. Cosmol. Astropart. Phys.},
   volume = {2022},
   pages = {038 (2022)},
   _year = {2022},
   _number = {02},
   _doi = {10.1088/1475-7516/2022/02/038},
   _url = {https://doi.org/10.1088/1475-7516/2022/02/038},
   _publisher = {IOP Publishing},
   _month = {feb},
}

@article{snowstorm,
   title = "{Efficient propagation of systematic uncertainties from calibration to analysis with the SnowStorm method in IceCube}",
   author = {Aartsen, M. G. and others},
   journal = {J. Cosmol. Astropart. Phys.},
   volume = {2019},
   pages = {048 (2019)},
   year = {2019},
   _number = {10},
   _doi = {10.1088/1475-7516/2019/10/048},
   _url = {https://doi.org/10.1088/1475-7516/2019/10/048},
}

@article{ice_tilt,
  author = {Abbasi, R. and others},
  title = "{An improved mapping of ice layer undulations for the IceCube Neutrino Observatory}",
  journal = {PoS},
  volume = {ICRC2023},
  pages = {975},
  year = {2023},
  _doi = {10.22323/1.444.0975},
}

@article{ug_flashers,
   title = "{The LED calibration systems for the mDOM and D-Egg sensor modules of the IceCube Upgrade: Design, production, testing and use in module calibration}",
   author = {Abbasi, R. and others},
   journal = {J. Instrum.},
   volume = {20},
   pages = {P11026 (2025)},
   year = {2025},
   _doi = {10.1088/1748-0221/20/11/P11026},
   _url = {https://doi.org/10.1088/1748-0221/20/11/P11026},
   _number = {11},
   _month = {nov},
}

@misc{gen2_tdr,
    author = {R. Abbasi and others},
    title = {{IceCube Gen2: Technical Design Report}},
    year = {2023},
    url = {https://icecube-gen2.wisc.edu/science/publications/tdr/}
}

@article{selfveto1,
  title = "{Vetoing atmospheric neutrinos in a high energy neutrino telescope}",
  author = {Sch\"onert, Stefan and Gaisser, Thomas K. and Resconi, Elisa and Schulz, Olaf},
  journal = {Phys. Rev. D},
  volume = {79},
  pages = {043009},
  year = {2009},
  _issue = {4},
  _numpages = {5},
  _month = {Feb},
  _publisher = {American Physical Society},
  _doi = {10.1103/PhysRevD.79.043009},
  _url = {https://link.aps.org/doi/10.1103/PhysRevD.79.043009}
}

@article{selfveto2,
   title = "{Generalized self-veto probability for atmospheric neutrinos}",
   author = {Gaisser, Thomas K. and Jero, Kyle and Karle, Albrecht and van Santen, Jakob},
   journal = {Phys. Rev. D},
   volume = {90},
   pages = {023009},
   year = {2014},
   _number = {2},
   _ISSN = {1550-2368},
   _DOI = {10.1103/physrevd.90.023009},
   _url = {http://dx.doi.org/10.1103/PhysRevD.90.023009},
   _publisher = {American Physical Society (APS)},
   _month = July,
}

@article{nuveto,
   title = "{Unified atmospheric neutrino passing fractions for large-scale neutrino telescopes}",
   author = {Arg\"{u}elles, C. A. and Palomares-Ruiz, S. and Schneider, A. and Wille, L. and Yuan, T.},
   journal = {J. Cosmol. Astropart. Phys.},
   volume = {2018},
   pages = {047 (2018)},
   _year = {2018},
   _number = {07},
   _doi = {10.1088/1475-7516/2018/07/047},
   _url = {https://doi.org/10.1088/1475-7516/2018/07/047},
   _month = {jul},
   _publisher = {},
}

@article{pocam,
   title = "{The POCAM as self-calibrating light source for the IceCube Upgrade}",
   author = {Christian Fruck and Felix Henningsen and Christian Spannfellner},
   journal = {PoS},
   volume = {ICRC2019},
   pages = {908},
   year = {2019},
   _eprint = {1908.09600},
   _archivePrefix = {arXiv},
   _url = {https://arxiv.org/abs/1908.09600},
}

@article{upgrade_prd,
  title = "{Physics potential of the IceCube Upgrade for atmospheric neutrino oscillations}",
  author = {Abbasi, R. and others},
  journal = {Phys. Rev. D},
  volume = {113},
  pages = {072009},
  year = {2026},
  _issue = {7},
  _numpages = {21},
  _month = {Apr},
  _publisher = {American Physical Society},
  _collaboration = {IceCube Collaboration},
  _doi = {10.1103/nnjw-jp1n},
  _url = {https://link.aps.org/doi/10.1103/nnjw-jp1n}
}

@article{i3_pmt,
   title = "{Calibration and characterization of the IceCube photomultiplier tube}",
   author = {Abbasi, R. and others},
   journal = {Nucl. Instrum. Methods Phys. Res., Sect. A},
   volume = {618},
   pages = {139},
   year = {2010},
   _number = {1--3},
   _ISSN = {0168-9002},
   _doi = {10.1016/j.nima.2010.03.102},
   _url = {http://dx.doi.org/10.1016/j.nima.2010.03.102},
   _publisher = {Elsevier BV},
   _month = jun,
}

@article{ngc,
   title = "{Evidence for neutrino emission from the nearby active galaxy NGC 1068}",
   author = {Abbasi, R. and others},
   journal = {Science},
   volume = {378},
   pages = {538--543},
   year = {2022},
   _number = {6619},
   _ISSN = {1095-9203},
   _doi = {10.1126/science.abg3395},
   _url = {http://dx.doi.org/10.1126/science.abg3395},
   _month = Nov,
}

@article{KM3NeT:2025npi,
    author = "Aiello, S. and others",
    title = "{Observation of an ultra-high-energy cosmic neutrino with KM3NeT}",
    journal = {Nature},
    volume = {638},
    pages = {376--382},
    year = {2025},
    _number = {8050},
    _doi = {10.1038/s41586-024-08543-1},
}

@article{txs,
   author = {Aartsen, M. G. and others},
   title = "{Neutrino emission from the direction of the blazar TXS 0506+056 prior to the IceCube-170922A alert}",
   journal = {Science},
   volume = {361},
   pages = {147--151},
   year = {2018},
   _number = {6398},
   _doi = {10.1126/science.aat2890},
   _URL = {https://www.science.org/doi/abs/10.1126/science.aat2890},
   _eprint = {https://www.science.org/doi/pdf/10.1126/science.aat2890},
}

@article{pdg2026,
   title = "{Review of Particle Physics}",
   author = "{{Particle Data Group}}",
   journal = {Int. J. Mod. Phys. A},
   volume = {41},
   pages = {2630011},
   year = {2026},
}

@article{pdf4lhc,
   title = "{PDF4LHC recommendations for LHC Run II}",
   author = {Butterworth, J. and others},
   journal = {J. Phys. G},
   volume = {43},
   pages = {023001},
   year = {2016},
   _DOI = {10.1088/0954-3899/43/2/023001},
}

@article{klasen_paukkunen,
   title = "{Nuclear Parton Distribution Functions After the First Decade of LHC Data}",
   author = {Klasen, M. and Paukkunen, H.},
   journal = {Annu. Rev. Nucl. Part. Sci.},
   volume = {74},
   pages = {49},
   year = {2024},
}

\appendix
\onecolumngrid
\begin{center}
\rule{0.5\textwidth}{0.5pt}
\end{center}
\section*{End Matter}
\twocolumngrid

\setcounter{equation}{0}
\renewcommand{\theequation}{EM-\arabic{equation}}

\begin{figure*}[ht]
    \centering
    \includegraphics[width=0.48\linewidth]{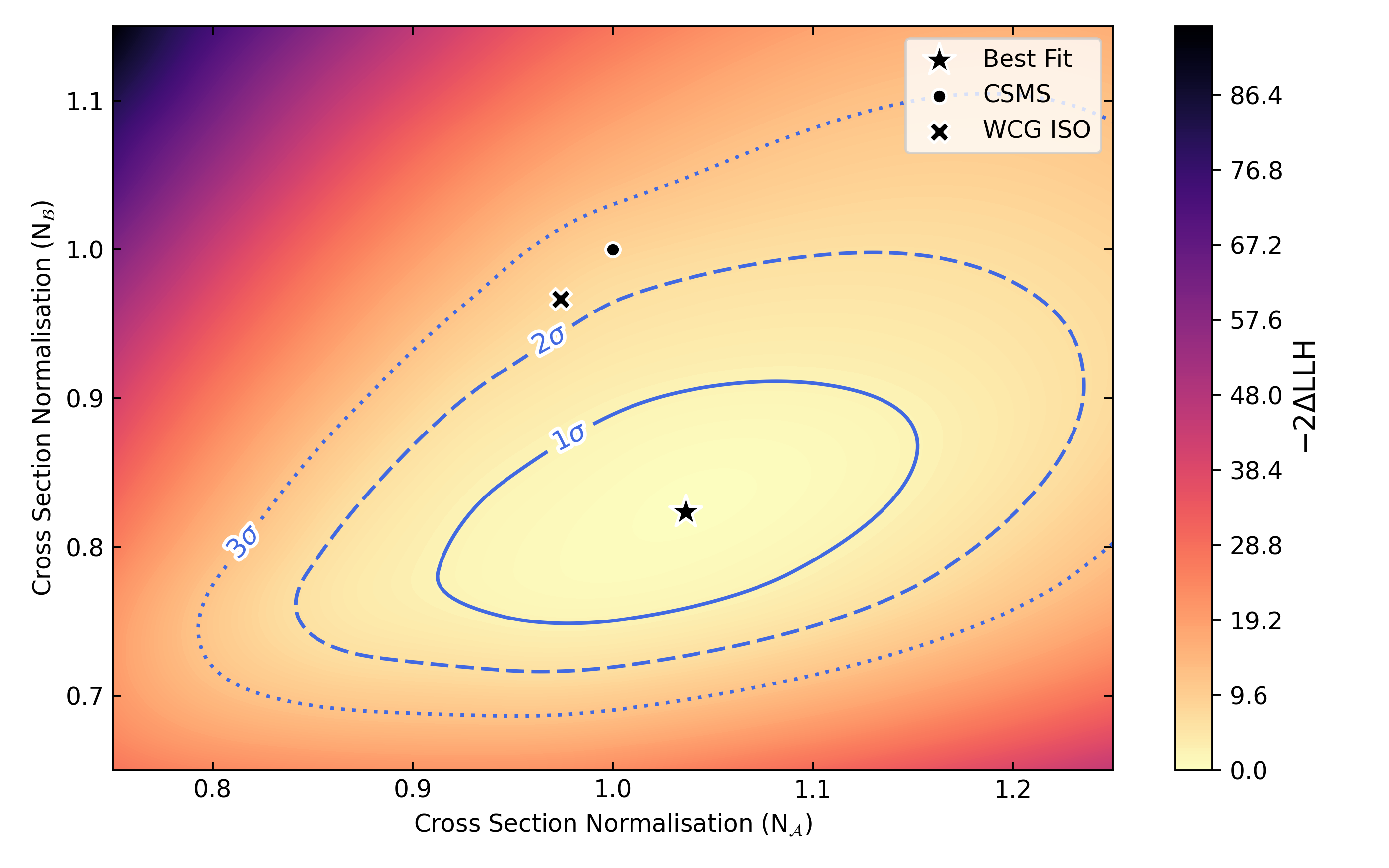}
    \includegraphics[width=0.48\linewidth]{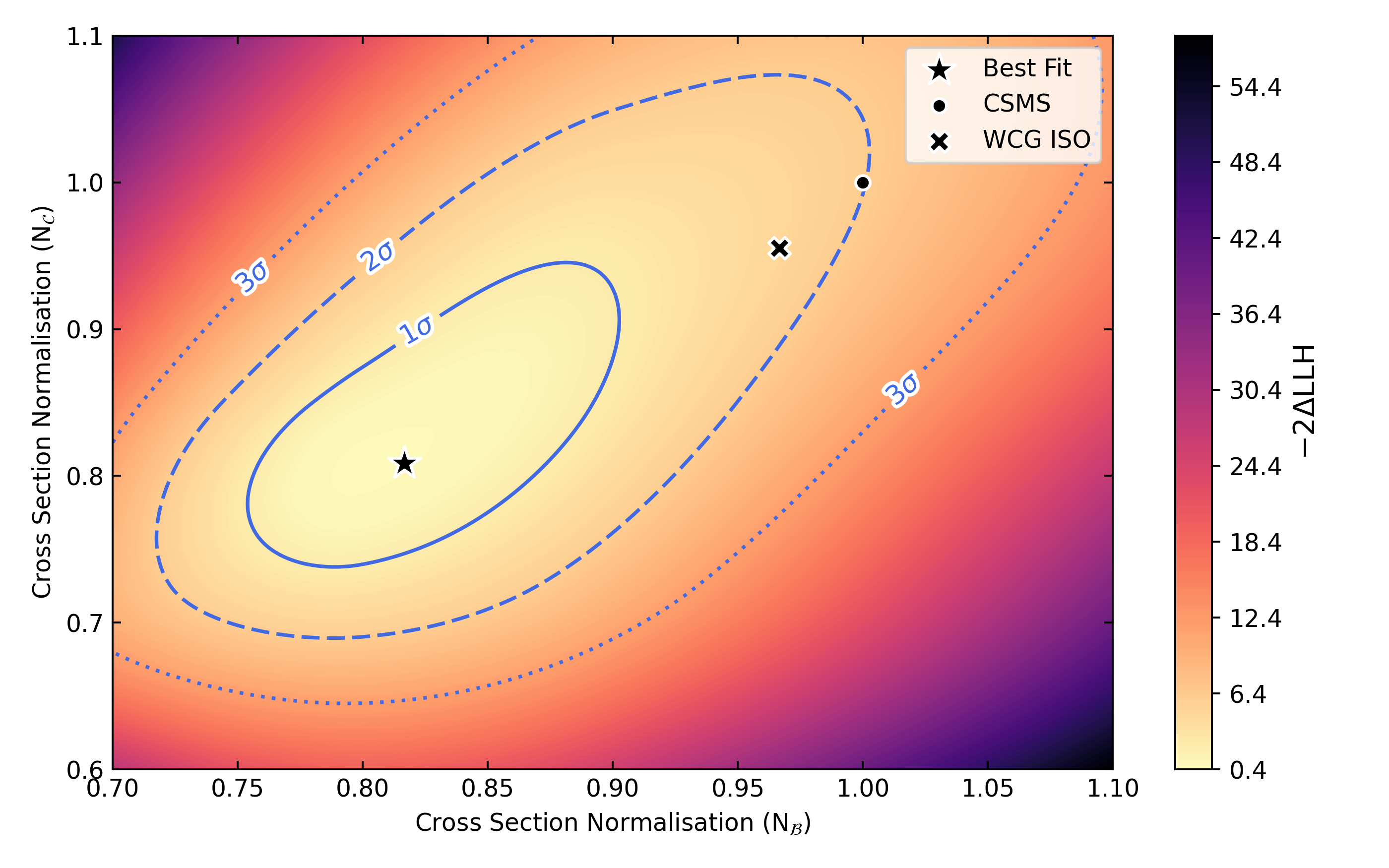}
    \includegraphics[width=0.48\linewidth]{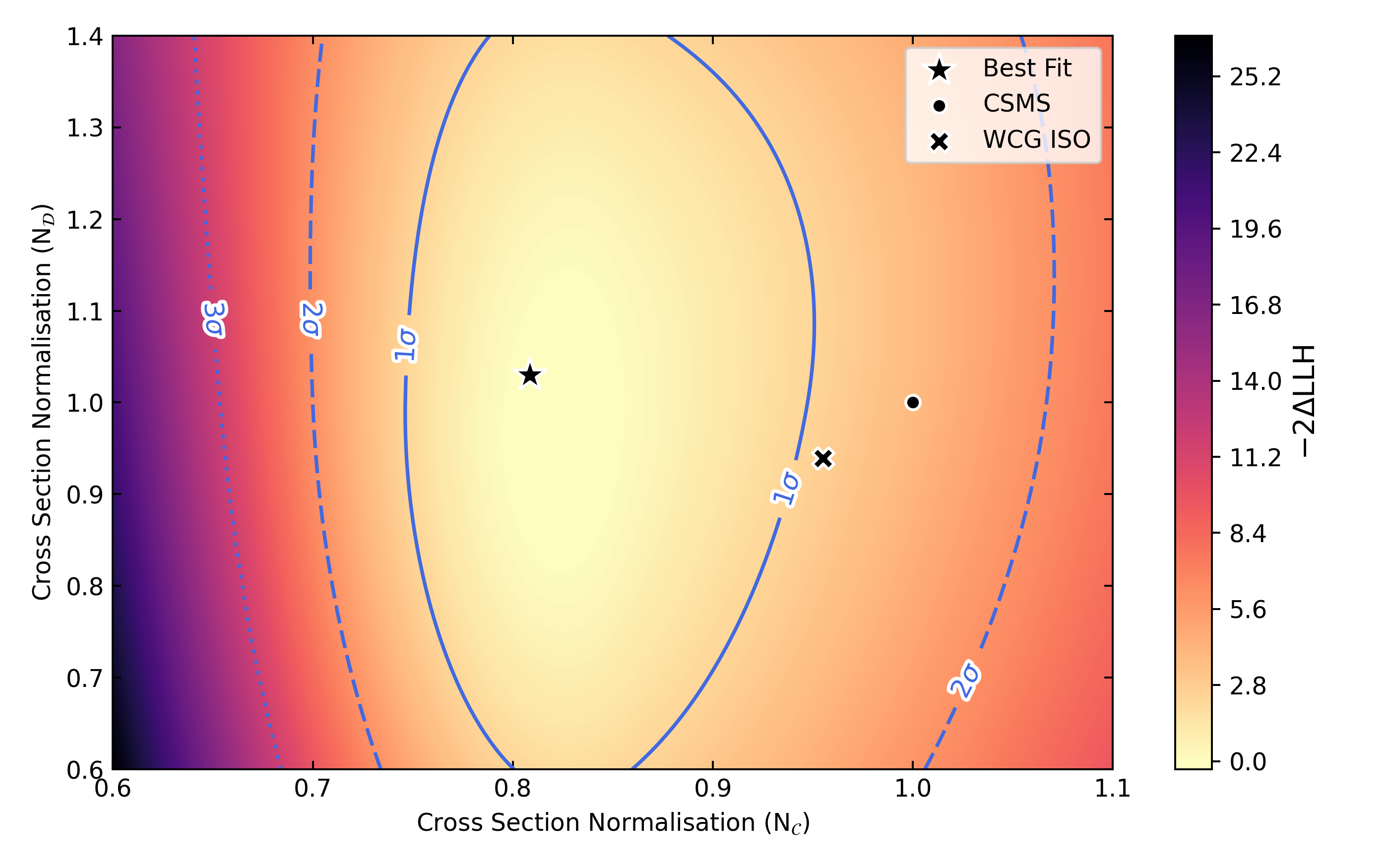}
    \includegraphics[width=0.48\linewidth]{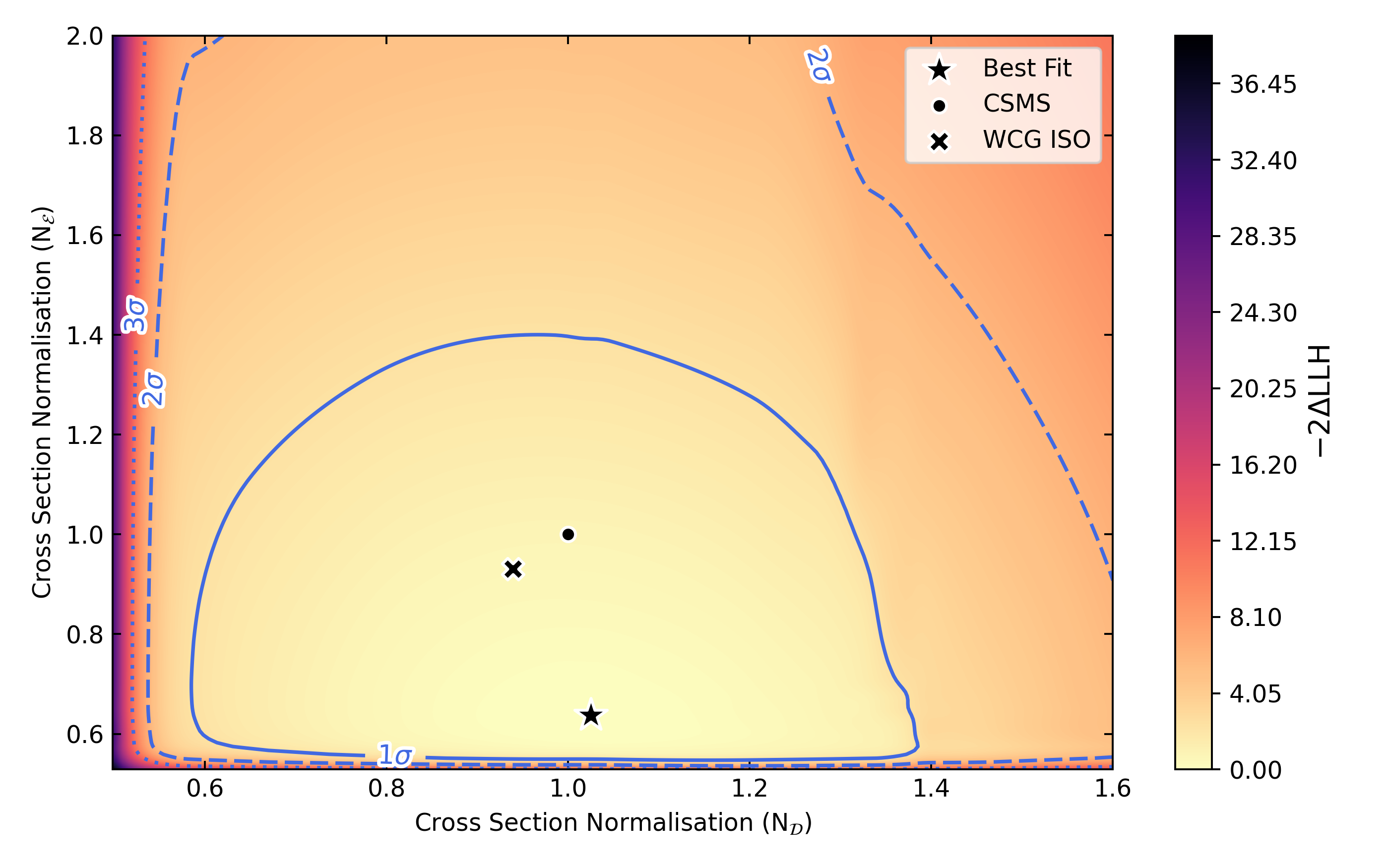}
    \caption{Profile likelihood landscape for neighboring signal parameters ($\mathrm{N}^{\mathcal{A-E}}$) determined relative to the baseline cross section model. This places the CSMS~\cite{csms} prediction at $(1,1)$ for each distribution, while the isoscalar WCG~\cite{weigel} prediction is computed relative to CSMS at the energies reported in table~\ref{tab:results}.}
    \label{fig:signal_correlations}
\end{figure*}

\textit{Validation Studies and Simulation Corrections}--- The analysis was developed in a blind manner using simulated events and a 10\% data subsample to avoid analysis bias. During the unblinding procedure, nuisance parameters and post-fit kinematic distributions were examined to assess agreement between the observed and simulated event distributions. At this stage, the signal parameters ($\mathrm{N}^{\mathcal{A-E}}$) remained blind. Motivated by residual discrepancies between data and simulation, track events with reconstructed energies below {$\sim\!$\SI{4.8}{\tera\electronvolt}} were removed from the sample, and the cascade zenith binning of Ref.~\cite{combined_fit_prl} was adopted.

Following this, initial inspection of the signal parameters was performed; however, it was discovered that incorrect priors were applied to the set of astrophysical flux nuisance parameters. The priors were corrected (now uniform priors over a wide range), and the analysis repeated. Table~\ref{table:systematics} reflects the final nuisance parameter configurations used in the analysis.

We also investigated potential mismodeling in the incident neutrino flux using an inject-recover test prior to unblinding. A Galactic-plane neutrino component consistent with Ref.~\cite{galactic_plane} was introduced to evaluate the impact of departures from the assumed isotropic astrophysical flux -- the impact is found to be small compared with the measurement uncertainties. 

Detector-level corrections are applied to Track events to account for final-state radiation (FSR)~\cite{fsr}, which transfers energy from the outgoing charged lepton to the hadronic shower, resulting in an approximately $5\%$ reduction in reconstructed track energy. Energy reconstruction for the Cascades sample is calorimetric, and is therefore largely unaffected by FSR corrections.

The 2D observable bin edges for the Tracks and Cascades follow uniform logarithmic scaling in reconstructed energy: Tracks:~[3.68, 7]\,log$_{10}$(GeV),~{25~bins}, {Cascades:}~[2.6, 7]\,log$_{10}$(GeV), {31~bins}, and is monotonic in reconstructed cosine theta for Tracks and three specific bins for Cascades: Tracks:~[-1, 0.0872],~{31~bins}, Cascades:~[-1, 0.2, 0.6, 1].

\begin{table*}[hbt!]
    \centering
    \caption{Summary of all nuisance parameters used in the fit. All
    parameters are assumed to be independent. Gaussian priors are given as
    mean $\pm$ width in the ``Nominal Value'' column; for uniform priors the
    nominal value is the reference point of the simulation. All seven parameters with Gaussian priors fit within $\pm1\sigma$ of the prior.}
    \begin{tabular}{c c c c l}
        \hline \hline
        Parameter & Range & Prior & Nominal Value & Description \\
        \hline
        \multicolumn{5}{l}{\textbf{Atmospheric Flux Parameters}} \\
        $\phi_\mathrm{conv}$   & $[0, \infty]$ & Uniform & $1.00$ & Conventional atmospheric $\nu$ flux normalization \\
        $\phi_\mathrm{prompt}$ & $[0, \infty]$ & Uniform  & $1.00$ & Prompt atmospheric $\nu$ flux normalization \\
        $\phi_\mathrm{muon}$   & $[0,\infty]$ & Gaussian & $1 \pm 0.5$ & Atmospheric muon flux normalization \\
        $\Delta\gamma$         & $[-0.5, 0.5]$ & Uniform & $0.00$ & Variation of the cosmic-ray spectral index \\
        H                      & $[-0.8, 0.8]$ & Gaussian & $0.00 \pm 0.15$ & Pion uncertainty parameterization from~\cite{barr_params} \\
        W                      & $[-0.6, 0.6]$ & Gaussian & $0.00 \pm 0.40$ & Kaon uncertainty parameterization from~\cite{barr_params} \\
        Y                      & $[-0.6, 0.6]$ & Gaussian & $0.00 \pm 0.30$ & Kaon uncertainty parameterization from~\cite{barr_params} \\
        $\eta_\mathrm{Self-Veto}$ & $[-1.35, 1.35]$ & Uniform & $0$ & Self-veto factor (Cascades only) \\
        \multicolumn{5}{l}{\textbf{Astrophysical Flux Parameters}} \\
        $\phi_\mathrm{astro}$  & $[0, \infty]$ & Uniform  & $1.77$ & Astrophysical $\nu$ flux normalization \\
        $\gamma_1$             & $[-1.0, 4.0]$ & Uniform  & $1.31$ & BPL spectral index below the break \\
        $\gamma_2$             & $[2.15, 3.55]$ & Uniform  & $2.74$ & BPL spectral index above the break \\
        $\log_{10}(E_\mathrm{break})$ & $[2.0, 5.0]$ & Uniform & $4.39$ & BPL break energy (GeV) \\
        
        $\phi_\mathrm{PeV}$    & $[0.0, 5.0]$ & Gaussian  & $3.22 \pm 1.05$ & $\nu$ flux normalization above \SI{1}{\peta\electronvolt} \\
        \multicolumn{5}{l}{\textbf{Detector Systematic Parameters}} \\
        $\epsilon_\mathrm{DOM}$         & $[0.9, 1.1]$ & Uniform & $1.00$ & DOM photo-detection efficiency \\
        
        $\epsilon_\mathrm{Absorption}$  & $[0.9, 1.1]$ & Gaussian & $1.00\pm0.05$ & Bulk ice absorption coefficient scaling \\
        
        $\epsilon_\mathrm{Scattering}$  & $[0.9, 1.1]$ & Gaussian & $1.00\pm 0.05$ & Bulk ice scattering coefficient scaling \\
        
        $\epsilon_\mathrm{HoleIce(p_0)}$ & $[-0.8, 0.6]$ & Uniform & $-0.27$ & Hole ice angular acceptance parameter $p_0$ \\
        
        $\epsilon_\mathrm{HoleIce(p_1)}$ & $[-0.2, 0.8]$ & Uniform & $-0.042$ & Hole ice angular acceptance parameter $p_1$ \\
        \hline \hline
    \end{tabular}
    \label{table:systematics}
\end{table*}

\textit{Signal Parameters}--- Correlations between the signal parameters ($\mathrm{N}^{\mathcal{A-E}}$) are driven to varying degrees by shared nuisance parameters and inaccuracies in reconstruction. The inter-parameter correlations are summarized in Table~\ref{tab:corr}.

For $\mathrm{N}^{\mathcal{A-C}}$, the largest correlations arise from the conventional flux and astrophysical flux normalizations, and their spectral shape parameters. With increasing energy, correlations between the conventional parameters and $\mathrm{N}^{\mathcal{D}}$ are relatively less significant, while the astrophysical spectral index above the break energy become most relevant. The separated high energy flux at \SI{1}{\peta\electronvolt} results in reduced correlation between $\mathrm{N}^{\mathcal{E}}$ and the \textit{astrophysical} flux assumption, where the normalization of the 1--\SI{10}{\peta\electronvolt} flux becomes the largest. The negative correlation between $\mathrm{N}^{\mathcal{D}}$ and $\mathrm{N}^{\mathcal{E}}$ is mainly driven by the inverted relationships between the astrophysical flux spectral index above the broken power-law break.

Additionally, profile likelihood scans were repeated in 2D over pairs of neighboring signal regions as shown in Fig.~\ref{fig:signal_correlations}. The likelihood fit global minimum is included for reference. In general, correlations between $\mathrm{N}^{\mathcal{A}}$ and $\mathrm{N}^{\mathcal{B}}$ as well as $\mathrm{N}^{\mathcal{B}}$ and $\mathrm{N}^{\mathcal{C}}$ are driven by shared uncertainties regarding the atmospheric neutrino flux. Interestingly, the $\mathrm{N}^{\mathcal{E}}$ lower-bound discussed in the main text remains visible under most values of $\mathrm{N}^{\mathcal{D}}$.

\begin{table}[bh!]
    \caption{Correlations between signal parameters, indexed by energy region ($\mathcal{A-E}$), calculated via the Hessian approximation at the likelihood best-fit.}
    \begin{tabular}{c | c c c c c}
        \hline
        \hline
        \vspace{0.2cm}
        $\mathcal{A}$ & 1.00 & - & - & - & - \\
        $\mathcal{B}$ & 0.70 & 1.00 & - & - & -\\
        $\mathcal{C}$ & 0.50 & 0.81 & 1.00 & - & -\\
        $\mathcal{D}$ & 0.05 & 0.09 & 0.04 & 1.00 & -\\
        $\mathcal{E}$ & 0.00 & 0.00 & 0.00 & -0.26 & 1.00\\
        \hline
          & $\mathcal{A}$ & $\mathcal{B}$ & $\mathcal{C}$ & $\mathcal{D}$ & $\mathcal{E}$\\
        \hline
        \hline
    \end{tabular}
    \label{tab:corr}
\end{table}

\end{document}